\documentclass[11pt]{article}
\usepackage[margin=1in]{geometry}
\usepackage{amsmath,amssymb,amsthm}
\newtheorem{theorem}{Theorem}
\newtheorem{lemma}{Lemma}[section]
\newtheorem{proposition}{Proposition}[section]
\theoremstyle{remark}
\newtheorem{remark}{Remark}[section]
\usepackage{booktabs}
\usepackage{graphicx}
\usepackage{threeparttable}
\usepackage[authoryear,round]{natbib}
\usepackage{hyperref}

\title{Quantile regression for panel data with higher-order autoregressive errors: Estimation and panel-robust inference}
\author{Ariel Linden\\[4pt]
\normalsize Department of Medicine, Division of Clinical Informatics \& Digital Transformation (DoC-IT),\\
\normalsize University of California, San Francisco, San Francisco, CA, USA\\[4pt]
\normalsize \texttt{ariel.linden@ucsf.edu}}
\date{}

\begin{document}

\maketitle

\begin{abstract}
\noindent Quantile regression examines changes across the outcome distribution, but panel applications must account for dependence within and between units. This study extends Cochrane--Orcutt (CO) and Prais--Winsten (PW) quantile regression with higher-order autoregressive errors to panel data. Monte Carlo simulations compare these estimators with quantile regression using heteroskedasticity- and autocorrelation-consistent (HAC) inference across panel dimensions, dependence structures, innovation distributions, and quantiles. PW estimation with score-based panel-corrected standard errors (PCSE) provided the most favorable combination of precision and inferential calibration in the designs examined. PW was more efficient than CO, particularly in short, persistent series. Standard errors that accounted for autoregressive errors but ignored cross-panel correlation underestimated uncertainty. HAC inference generally over-rejected under positive persistence, and its apparent power advantage largely disappeared after size adjustment. Additional analyses demonstrated that covariance adjustment did not compensate for omitted autoregressive dynamics. An application to monthly PM$_{2.5}$ concentrations across nine San Francisco Bay Area counties illustrates the methods. Implemented in the community-contributed Stata package \texttt{xtqregark}, PW estimation with PCSE offers a practical starting point, alongside careful specification of trends, seasonality, and autoregressive dynamics.

\end{abstract}

\section{Introduction}\label{sec:intro}

Panel and cross-sectional time-series (CSTS) data are common in the social, health, and policy sciences \citep{hsiao2003,baltagi2021}. Repeated observations on the same units allow researchers to examine changes over time and differences between units. While linear regression describes changes in the conditional mean, substantive questions may concern the median or other regions of the outcome distribution. Quantile regression provides a complementary framework for examining these differences without requiring covariate effects to be the same throughout the distribution \citep{koenker1978,koenker2005}. For example, an intervention may reduce unusually high outcomes or alter variability without producing a corresponding change in the mean.

For time-series data, quantile regression has been extended to incorporate autoregressive errors, including joint estimation of regression and autoregressive parameters using an expectation--maximization algorithm \citep{tian2018}. An alternative retains ordinary quantile-regression coefficient estimates and adjusts their covariance matrix for heteroskedasticity and serial dependence \citep{galvao2024}. These developments provide quantile-regression counterparts to two established strategies in linear regression: explicitly modeling autoregressive errors or accounting for serial dependence through heteroskedasticity- and autocorrelation-consistent (HAC) inference.

The present study extends Cochrane--Orcutt (CO)- and Prais--Winsten (PW)-type estimation \citep{cochrane1949,praiswinsten1954,vougas2021} to quantile regression for panel data with higher-order autoregressive errors, building on time-series quantile regression with autoregressive errors \citep{tian2018}. The proposed framework jointly estimates the regression and autoregressive parameters and provides score-based panel-corrected standard errors (PCSE) and Driscoll--Kraay (DK) covariance estimators, building on approaches developed for linear CSTS regression and subsequently extended to autoregressive linear and beta-regression models \citep{beck1995,driscoll1998,linden2026praiskpanel,linden2026xtbetark}. To the author's knowledge, these elements have not previously been combined for CO- and PW-type panel quantile regression. The framework complements robust inference for panel quantile regression with common shocks, which does not explicitly estimate an autoregressive-error model \citep{chiang2026}. Together, these approaches permit evaluation of whether modeling serial dependence explicitly offers advantages over relying on HAC inference, while retaining a quantile-regression framework. Comparing CO and PW additionally assesses the value of retaining transformed initial observations, while comparing PCSE and DK assesses the consequences of imposing a structured contemporaneous covariance adjustment.

In this paper, Monte Carlo simulations are used to evaluate these estimation and covariance approaches, with autoregressive linear regression included as a benchmark. The simulations examine AR(1)--AR(3) processes across series lengths, panel sizes, persistence patterns, innovation distributions, and quantiles, with additional analyses addressing model misspecification and departures from the covariance assumptions. Performance is assessed through bias, precision, confidence-interval coverage, Type I error, and size-adjusted power. The methods are then illustrated using monthly PM$_{2.5}$ concentrations across the nine San Francisco Bay Area counties to evaluate a winter wood-burning restriction. The analyses use the community-contributed Stata package \texttt{xtqregark} \citep{linden2026xtqregark}.

\section{Methods}\label{sec:methods}

This section introduces the quantile-AR($k$) panel model and the CO- and PW-type estimators, followed by the conventional, PCSE, and DK covariance estimators. The asymptotic framework and scope of inference are then outlined. Finally, the simulation design and performance measures used to evaluate the methods are described.

\subsection{Quantile AR(\texorpdfstring{$k$}{k}) panel model}\label{sec:model}

Let $y_{it}$ denote the outcome for panel $i=1,\ldots,N$ at time $t$, and let $\mathbf{x}_{it}$ contain deterministic regressors, including an intercept. The regression model with autoregressive errors is
\begin{equation}\label{eq:model}
y_{it} = \mathbf{x}_{it}'\boldsymbol{\beta} + u_{it}, \qquad
u_{it} = \sum_{j=1}^{k}\rho_j u_{i,t-j} + \varepsilon_{it},
\end{equation}
where the autoregressive coefficients $\boldsymbol{\rho}=(\rho_1,\ldots,\rho_k)'$ are common across panels. Let $\mathcal{F}_{t-1}$ denote the joint history of all panels through time $t-1$, together with the deterministic regressors. The innovations are assumed to have a constant $\tau$th conditional quantile given $\mathcal{F}_{t-1}$. After absorbing that constant into the intercept, the conditional quantile of the outcome is
\begin{equation}\label{eq:condq}
Q_\tau(y_{it}\mid\mathcal{F}_{t-1}) = \mathbf{x}_{it}'\boldsymbol{\beta}(\tau) + \sum_{j=1}^{k}\rho_j\left\{y_{i,t-j} - \mathbf{x}_{i,t-j}'\boldsymbol{\beta}(\tau)\right\}.
\end{equation}
Serial dependence therefore enters through the deviations of preceding outcomes from their deterministic predictions. Under the location-shift specification used in the simulations, the regression slopes are common across quantiles, while the intercept varies with $\tau$.

For given $\boldsymbol{\rho}$, define the quasi-differenced outcome and regressors as
\[
\widetilde y_{it}(\boldsymbol{\rho}) = y_{it} - \sum_{j=1}^{k}\rho_j y_{i,t-j}, \qquad
\widetilde{\mathbf{x}}_{it}(\boldsymbol{\rho}) = \mathbf{x}_{it} - \sum_{j=1}^{k}\rho_j \mathbf{x}_{i,t-j}.
\]
Let $c_\tau(v) = v\{\tau - I(v<0)\}$ denote the quantile check function \citep{koenker1978}, and let $\mathcal{C}_i$ contain observations for which all $k$ required within-panel lags are available. The conditional CO-type estimator minimizes
\begin{equation}\label{eq:co}
S_{\mathrm{CO}}(\boldsymbol{\beta},\boldsymbol{\rho}) = \sum_{i=1}^{N}\sum_{t\in\mathcal{C}_i} c_\tau\!\left\{\widetilde y_{it}(\boldsymbol{\rho}) - \widetilde{\mathbf{x}}_{it}(\boldsymbol{\rho})'\boldsymbol{\beta}\right\}.
\end{equation}
The first $k$ observations of each uninterrupted panel segment supply the initial conditions but do not contribute directly to this criterion \citep{cochrane1949,tian2018}.

The PW-type estimator additionally incorporates transformed initial observations \citep{praiswinsten1954,vougas2021}. Let $\boldsymbol{\Gamma}_k(\boldsymbol{\rho})$ denote the autocovariance matrix of the first $k$ errors from a stationary AR($k$) process with unit innovation variance. A transformation matrix $\mathbf{P}(\boldsymbol{\rho})$ is chosen such that
\[
\mathbf{P}\boldsymbol{\Gamma}_k\mathbf{P}' = \mathbf{I}_k.
\]
For AR(1), $P=(1-\rho_1^2)^{1/2}$. The initial outcomes and corresponding regressor rows are transformed using the same matrix. For a panel without gaps, the PW criterion is
\begin{equation}\label{eq:pw}
S_{\mathrm{PW}}(\boldsymbol{\beta},\boldsymbol{\rho}) = S_{\mathrm{CO}}(\boldsymbol{\beta},\boldsymbol{\rho}) + \sum_{i=1}^{N}\sum_{t=1}^{k} c_\tau\!\left\{\widetilde y_{it}(\boldsymbol{\rho}) - \widetilde{\mathbf{x}}_{it}(\boldsymbol{\rho})'\boldsymbol{\beta}\right\}.
\end{equation}
For panels with gaps, the initial-observation treatment is applied separately to each uninterrupted segment. Retaining these observations can be particularly consequential in short, persistent series, where quasi-differencing removes much of the variation in slowly changing regressors.

The parameters $\boldsymbol{\theta}=(\boldsymbol{\beta}',\boldsymbol{\rho}')'$ are estimated jointly through profile minimization. For fixed $\boldsymbol{\rho}$, both criteria are linear quantile-regression problems in $\boldsymbol{\beta}$, solved using the Frisch--Newton interior-point algorithm \citep{portnoy1997}. The resulting profile criterion is minimized over the stationarity region using a grid search followed by Nelder--Mead refinement from several starting points. Lags are formed only within uninterrupted panel segments, allowing the estimators to accommodate unbalanced panels and gaps. The theoretical results concern global minimizers of the stated criteria; numerical convergence alone does not establish global optimality.

Because the quantile restriction applies to the innovations, the regression intercept does not automatically represent the corresponding quantile of the stationary outcome distribution. For interpretation, \texttt{xtqregark} reports an adjusted pooled baseline quantile, defined in Supplement~\ref{app:base}. This adjustment leaves the slope coefficients unchanged.

\subsection{Panel-robust covariance estimation}\label{sec:vce}

The covariance estimators account for uncertainty in the regression and autoregressive parameters jointly. Let
\[
r_{it} = \widetilde y_{it}(\widehat{\boldsymbol{\rho}}) - \widetilde{\mathbf{x}}_{it}(\widehat{\boldsymbol{\rho}})'\widehat{\boldsymbol{\beta}}
\]
denote the residual of a contributing observation, and let $\psi_{it}=\tau-I(r_{it}<0)$ denote its quantile score. Define $\mathbf{g}_{it}=-\partial r_{it}/\partial\boldsymbol{\theta}$, evaluated at $\widehat{\boldsymbol{\theta}}$. For observations with complete autoregressive lags,
\[
\mathbf{g}_{it} = \left(\widetilde{\mathbf{x}}_{it}',\ \widehat u_{i,t-1},\ldots,\widehat u_{i,t-k}\right)', \qquad \widehat u_{it} = y_{it}-\mathbf{x}_{it}'\widehat{\boldsymbol{\beta}}.
\]
For the transformed initial observations under PW estimation, $\mathbf{g}_{it}$ includes the corresponding derivatives of $\mathbf{P}(\boldsymbol{\rho})$. The joint estimating equations are therefore approximately
\[
\sum_i\sum_t\psi_{it}\mathbf{g}_{it}=\mathbf{0}.
\]
Each observation contributes a scalar quantile score multiplied by a vector containing the regression and autoregressive derivatives.

The PCSE and DK estimators use the same estimated sensitivity matrix, or sandwich ``bread,''
\begin{equation}\label{eq:bread}
\widehat{\mathbf{H}} = \sum_i\sum_t\widehat f_{it}\,\mathbf{g}_{it}\mathbf{g}_{it}', \qquad
\widehat f_{it} = \frac{I(|r_{it}|\le c_T)}{2c_T}.
\end{equation}
This is a kernel-based estimate of the density contribution at the fitted quantile \citep{powell1991}. The bandwidth is
\[
c_T = \kappa\left\{\Phi^{-1}(\tau+h_T)-\Phi^{-1}(\tau-h_T)\right\},
\]
where $\kappa$ is the smaller of the residual standard deviation and the residual interquartile range divided by 1.34, and $h_T$ is the Hall--Sheather bandwidth \citep[][Section 3.4]{hallsheather1988,koenker2005}. The observation-specific contributions allow the sensitivity matrix to accommodate differences in error spread across panels or time, subject to the regularity conditions described in Section~\ref{sec:asymp}. PCSE and DK differ in how they estimate the covariance of the joint estimating contributions.

\subsubsection{Conventional covariance estimator}

The conventional estimator is
\[
\widehat{\mathbf{V}}_{\mathrm{iid}} = \tau(1-\tau)\widehat s^{\,2}(\mathbf{G}'\mathbf{G})^{-1},
\]
where $\mathbf{G}$ stacks the rows $\mathbf{g}_{it}'$, and $\widehat s$ is the estimated sparsity, or reciprocal density at the fitted quantile \citep{koenker1978,koenker2005}. It treats the contributing observations as independent after fitting the autoregressive model and uses a common sparsity estimate.

\subsubsection{Panel-corrected covariance estimator}

The PCSE estimator adapts the contemporaneous covariance structure of \citet{beck1995}, as extended to PW regression with AR($k$) errors by \citet{linden2026praiskpanel}, to the quantile scores. Let $\mathcal{T}_{ij}$ contain the calendar times at which panels $i$ and $j$ both contribute observations, and let $T_{ij}=|\mathcal{T}_{ij}|$. Define
\[
\widehat\Sigma_{ij} = \frac{1}{T_{ij}}\sum_{t\in\mathcal{T}_{ij}}\psi_{it}\psi_{jt},
\]
\begin{equation}\label{eq:pcse}
\widehat{\mathbf{M}}_{\mathrm{PCSE}} = \sum_{i=1}^{N}\sum_{j=1}^{N}\widehat\Sigma_{ij}\sum_{t\in\mathcal{T}_{ij}}\mathbf{g}_{it}\mathbf{g}_{jt}', \qquad
\widehat{\mathbf{V}}_{\mathrm{PCSE}} = \widehat{\mathbf{H}}^{-1}\widehat{\mathbf{M}}_{\mathrm{PCSE}}\widehat{\mathbf{H}}^{-1}.
\end{equation}
The diagonal terms use all contributing observations within each panel; panel pairs with no overlapping calendar times contribute nothing.

PCSE estimates a time-invariant contemporaneous score covariance for each panel pair and combines it with the corresponding design cross-products. It contains no lagged covariance terms and therefore relies on the autoregressive specification to remove temporal dependence from the estimating contributions. Its additional restriction is that contemporaneous score covariance can be separated from the design cross-products. When panels are independent, the off-diagonal score covariances approach zero and the diagonal terms approach $\tau(1-\tau)$, yielding the usual quantile-regression sandwich form \citep{koenker2005}.

\subsubsection{Driscoll--Kraay covariance estimators}

The DK estimator first aggregates the joint estimating contributions across panels at each calendar time \citep{driscoll1998}. Let $\mathcal{A}_t$ denote the panels contributing at time $t$, including transformed initial observations when PW estimation is used, and define
\[
\mathbf{h}_t = \sum_{i\in\mathcal{A}_t}\psi_{it}\mathbf{g}_{it}.
\]
The covariance component is
\begin{equation}\label{eq:dk}
\widehat{\mathbf{M}}_L = \sum_t\mathbf{h}_t\mathbf{h}_t' + \sum_{j=1}^{L}w_j\sum_{t>j}\left(\mathbf{h}_t\mathbf{h}_{t-j}' + \mathbf{h}_{t-j}\mathbf{h}_t'\right), \qquad
w_j = 1-\frac{j}{L+1},
\end{equation}
giving
\[
\widehat{\mathbf{V}}_{\mathrm{DK}(L)} = \widehat{\mathbf{H}}^{-1}\widehat{\mathbf{M}}_L\widehat{\mathbf{H}}^{-1}.
\]
At $L=0$, DK uses the contemporaneous outer products of the aggregated contributions without imposing the PCSE separation between score covariance and design cross-products. With panel indicators and no autoregressive-error model, this is the contemporaneous-score covariance estimator considered by \citet{chiang2026}. Positive bandwidths additionally incorporate temporal covariance in the aggregate scores.

Tests using PCSE or DK standard errors employ a $t$ reference distribution with $T-p$ degrees of freedom. Here, $T$ is the number of calendar periods and $p$ counts the estimated coefficients, including the autoregressive coefficients but excluding panel indicators. This finite-sample convention reflects the time dimension on which the covariance estimators rely. Tests using conventional standard errors employ the normal reference distribution.

\subsection{Asymptotic framework and scope}\label{sec:asymp}

The inferential framework treats $N$ as fixed and $T\to\infty$, viewing the panels jointly as a fixed-dimensional multivariate time series. It therefore permits contemporaneous dependence across panels without requiring the number of panels to increase. The framework assumes correct specification of the regression and autoregressive components, identification of $\boldsymbol{\theta}_0$, autoregressive roots outside the unit circle, and a true autoregressive parameter vector in the interior of the stationarity region. Additional requirements include conditional innovation densities that are continuous and bounded away from zero near the fitted quantile, suitable moment and weak-dependence conditions, and a nondegenerate normalized design.

Let $\mathbf{D}_T$ be a diagonal scaling matrix with elements $T^{1/2}$ for non-trending parameters and $T^{3/2}$ for coefficients on unscaled linear time trends. Define
\[
\mathbf{H} = \operatorname*{plim}_{T\to\infty}\mathbf{D}_T^{-1}\left\{\sum_i\sum_t f_{it}(0\mid\mathcal{F}_{t-1})\,\mathbf{g}_{it}\mathbf{g}_{it}'\right\}\mathbf{D}_T^{-1},
\]
\[
\mathbf{M} = \lim_{T\to\infty}\operatorname{Var}\left\{\mathbf{D}_T^{-1}\sum_t\mathbf{h}_t(\boldsymbol{\theta}_0)\right\},
\]
where $f_{it}(0\mid\mathcal{F}_{t-1})$ is the conditional density of the centered innovation at zero. The corresponding sandwich limiting distribution is
\begin{equation}\label{eq:asym}
\mathbf{D}_T\left(\widehat{\boldsymbol{\theta}}-\boldsymbol{\theta}_0\right)\xrightarrow{d}N\!\left(\mathbf{0},\,\mathbf{H}^{-1}\mathbf{M}\mathbf{H}^{-1}\right).
\end{equation}
For the CO estimator, Theorem~\ref{thm:co} in the Supplement establishes (\ref{eq:asym}) under explicit conditions on the model, dependence, conditional densities, and design. The proof extends arguments for nonlinear dynamic quantile regression \citep{weiss1991,englemanganelli2004} to the joint estimation of regression and autoregressive coefficients with deterministic trend and intervention regressors. The scaling matrix is used only to describe the limiting distribution. The finite-sample covariance estimators in (\ref{eq:pcse}) and (\ref{eq:dk}) remain in their unnormalized form.

Theorem~\ref{thm:pw} establishes first-order equivalence of PW and CO estimation. Theorem~\ref{thm:vce} establishes consistency of the kernel-based sensitivity matrix and DK covariance estimation with any fixed bandwidth, and of PCSE under the additional conditional score-covariance factorization and design conditions. These results do not cover the growing-bandwidth DK(NW) specification.

Proposition~\ref{prop:base} provides a first-order representation for the reported baseline quantile under additional conditions. Its implemented standard error is treated as an approximation, as discussed in Supplement~\ref{app:base}.

Under the correctly specified conditional quantile model,
\[
E(\psi_{it}\mid\mathcal{F}_{t-1})=0.
\]
For observations with complete autoregressive lags, $\mathbf{g}_{it}$ is measurable with respect to $\mathcal{F}_{t-1}$. The aggregate estimating contribution $\mathbf{h}_t(\boldsymbol{\theta}_0)$ is consequently a martingale difference: its conditional expectation given the joint past is zero. Its long-run covariance then reduces to its contemporaneous covariance, motivating DK(0) without additional lagged terms. Contemporaneous cross-panel dependence is compatible with this condition.

PCSE imposes the additional restriction that contemporaneous score covariance is stable over time and separable from the design cross-products. DK(0) avoids that restriction, while positive-bandwidth DK additionally accommodates temporal covariance in the aggregate estimating contributions. These covariance adjustments do not, however, correct misspecification of the conditional quantile model, omitted autoregressive dynamics, or unmodeled panel heterogeneity. The martingale-difference argument therefore does not automatically apply under such misspecification.

Quantile regression relying solely on HAC inference does not explicitly remove serial dependence through an autoregressive-error model. Its estimating contributions may therefore remain serially correlated, requiring estimation of their long-run covariance. Under the usual HAC framework, consistency generally requires a bandwidth that increases with $T$ at an appropriate rate; DK(0) is insufficient when nonzero lagged score covariances contribute to that long-run covariance.

Two further qualifications apply. First, the transformed initial observations under PW estimation satisfy the quantile restriction exactly only under particular innovation distributions. Their contribution is asymptotically negligible when $N$, $k$, and the number of uninterrupted segments remain fixed as $T$ increases. Second, deterministic time trends do not imply stochastic unit roots: the required stability concerns the autoregressive errors.

\subsection{Simulation study}\label{sec:sim}

The simulation study follows the ADEMP framework---aims, data-generating mechanisms, estimands, methods, and performance measures \citep{morris2019}. Its design adapts the panel beta-regression simulation of \citet{linden2026xtbetark} to the quantile-AR($k$) model. A primary factorial design evaluates performance under correct specification, and five focused analyses examine departures from the primary conditions.

\subsubsection{Data-generating mechanism}

For each panel, time is indexed by $t=0,\ldots,T-1$, with an intervention beginning at $t_0=\lfloor T/2\rfloor$. Outcomes are generated from a single-group interrupted time series model,
\begin{equation}\label{eq:dgp}
y_{it} = \beta_0 + \alpha_i + \beta_1 t + \beta_2 D_t + \beta_3 D_t(t-t_0) + u_{it},
\end{equation}
where $D_t = I(t\ge t_0)$. Here, $\beta_0+\alpha_i$ is the panel-specific baseline level, $\beta_1$ is the pre-intervention slope, $\beta_2$ is the immediate level change, and $\beta_3$, the primary simulation estimand, is the intervention-associated change in slope \citep{linden2015,linden2017}. Throughout, $\beta_0=10$ and $\beta_1=\beta_2=0$. Panel effects are defined as
\[
\alpha_i = h\left\{\frac{i-1}{N-1}-\frac12\right\},
\]
giving evenly spaced baseline levels over a range of width $h$. The primary design uses $h=0$; nonzero values are introduced in the panel-heterogeneity analysis.

The errors $u_{it}$ follow the AR($k$) process in (\ref{eq:model}), with innovations
\begin{equation}\label{eq:innov}
\varepsilon_{it} = \lambda_i c_t + \sqrt{1-\lambda_i^2}\,v_{it}.
\end{equation}
The common shock $c_t$ and idiosyncratic terms $v_{it}$ are mutually independent draws from a distribution $F$ with mean zero and unit variance, independently across time. The innovations consequently have unit variance and pairwise cross-panel correlation $\lambda_i\lambda_j$. Thus, the common shock introduces contemporaneous cross-panel dependence, while the autoregressive process generates temporal dependence. Unless otherwise specified, $F$ is standard normal. Each replication begins with 200 burn-in observations per panel, generated under the baseline level with the common shock active and discarded before estimation.

To maintain comparable intervention magnitudes across series lengths, the effect is specified as the cumulative change in level at the final retained period, measured in innovation standard deviations. Let $\delta$ denote this change and $m=T-1-t_0$. The slope change is then
\begin{equation}\label{eq:beta3}
\beta_3(T,\delta) = \frac{\delta}{m}.
\end{equation}
The cumulative effect therefore remains fixed as $T$ increases, while the per-period slope change decreases. Under the null, $\delta=0$, the deterministic component is constant within each panel. Because the intervention changes only the deterministic location, the true slope change is the same across quantiles.

Three autoregressive patterns are examined:
\begin{equation}\label{eq:arvec}
\begin{array}{lccc}
 & \mathrm{AR}(1) & \mathrm{AR}(2) & \mathrm{AR}(3)\\[2pt]
\text{Mild positive} & 0.40 & (0.355,\;0.045) & (0.49,\;-0.126,\;0.036)\\
\text{Oscillatory} & -0.60 & (-0.24,\;-0.36) & (-0.44,\;-0.232,\;0.072)\\
\text{High persistence} & 0.70 & (0.627,\;0.073) & (0.79,\;-0.153,\;0.063).
\end{array}
\end{equation}
All generating coefficient vectors satisfy the autoregressive stability condition. The coefficients are rounded for presentation. Within each pattern, the vectors match the long-run multiplier, $1/(1-\sum_j\rho_j)$, across AR orders: approximately 1.67, 0.62, and 3.33 for the mild-positive, oscillatory, and high-persistence conditions, respectively. Where feasible, they also match the dominant-root modulus.

\subsubsection{Primary design}

Table~\ref{tab:design} summarizes the primary design and the five focused analyses. The primary design evaluates correctly specified models across autoregressive orders $k=1,2,3$, the three persistence patterns in (\ref{eq:arvec}), panel sizes $N=10,20$, series lengths $T=30,60,100,200$, and cumulative effects $\delta=0,1.5,2.0$. Panels are either independent, with $\lambda_i=0$, or contemporaneously correlated, with homogeneous loadings $\lambda_i=\sqrt{\rho_x}$, where $\rho_x=0.20$ denotes the pairwise innovation correlation. The full factorial design comprises 432 cells, all evaluated at the median, $\tau=0.5$.

Each generated dataset is fitted using PW- and CO-type quantile regression at the true autoregressive order. For each estimator, six covariance specifications are evaluated: conventional, PCSE, DK(0), DK($k$), DK($2k$), and DK with the Newey--West bandwidth rule, denoted DK(NW), where
\[
L_{\mathrm{NW}}=\left\lfloor4(T/100)^{2/9}\right\rfloor.
\]
The HAC benchmark uses ordinary quantile regression without an autoregressive-error model, with conventional, PCSE, DK(0), DK($k$), truncated-kernel DK($k$), and DK(NW) covariance estimators \citep{neweywest1987,galvao2024}. The truncated-kernel specification uses equal weights, $w_j=1$, through lag $k$. Because its covariance sum is not guaranteed to be positive semidefinite, negative eigenvalues are set to zero.

When panel indicators are included, the HAC benchmark's point estimator is the fixed-effects quantile-regression estimator considered by \citet{chiang2026}. The least-squares (LS) benchmark estimates the conditional mean using iterated PW estimation at the true autoregressive order with panel-corrected standard errors \citep{linden2026praiskpanel,linden2026xtpraisk}.

Within each estimation approach, the coefficient estimates are identical across covariance specifications. This separates the performance of the point estimators from the consequences of the covariance estimator used for inference.

\subsubsection{Focused analyses}

Five focused analyses examine departures from the primary design (Table~\ref{tab:design}).

The AR-order misspecification analysis evaluates underfitted, correctly specified, and overfitted models using processes with substantial higher-order coefficients. The generating coefficients are $\boldsymbol{\rho}=0.40$, $(0.30,0.25)$, and $(0.30,0.20,0.15)$ under moderate persistence, and $\boldsymbol{\rho}=0.70$, $(0.50,0.30)$, and $(0.45,0.20,0.20)$ under high persistence. Panels are independent. Each dataset is fitted at orders $k-1$, $k$, and $k+1$, as applicable, to assess the consequences of omitted or unnecessary autoregressive terms and whether positive-bandwidth DK improves inference when omitted dynamics leave serial dependence in the estimating contributions.

The panel-heterogeneity analysis introduces panel-specific baseline levels spanning $h=0.5$ or $1.5$ innovation standard deviations. Each dataset is fitted both without and with panel indicators. Estimated autoregressive coefficients are retained as a secondary outcome to assess whether unmodeled differences in baseline levels are absorbed by the autoregressive process.

The PCSE-restriction analysis examines changes in cross-panel dependence and error scale at the intervention. Three variants are evaluated: stable homogeneous dependence with $\rho_x=0.20$; an increase in the pairwise innovation correlation from 0.20 to 0.50; and a doubling of the innovation scale while retaining the original correlation. The correlation change directly challenges the assumption of a time-invariant contemporaneous score covariance. The scale change preserves the median score signs but changes the innovation density and the distribution of the lagged errors entering the joint estimating contributions. All variants use $T=200$ to distinguish these departures from ordinary short-series behavior. The innovations retain a zero conditional median, preserving the median restriction in each variant.

The heterogeneous-dependence analysis replaces homogeneous common-shock loadings with unequal loadings $\lambda_i=sw_i$, where $w_i$ is evenly spaced from 0.7 to 1.3. The multiplier $s$ is calibrated to give an average pairwise innovation correlation of $\rho_x=0.20$ or $0.50$. The first condition holds average dependence at the primary-design level while introducing variation across panel pairs; the second examines stronger dependence.

Finally, the distribution-and-quantile analysis uses standard normal, unit-variance $t_3$, and centered, unit-variance $\chi^2_4$ distributions for the common and idiosyncratic components in (\ref{eq:innov}). Each dataset is fitted at $\tau=0.25$, $0.50$, and $0.75$. The true baseline levels used to evaluate intercept coverage are obtained analytically under normality and from $2\times10^6$ simulated draws of the stationary error distribution otherwise.

\subsubsection{Performance measures and Monte Carlo uncertainty}

For the primary estimand, $\beta_3$, point-estimation performance is assessed using bias, empirical standard deviation (ESE), and root mean squared error (RMSE). Inferential performance is assessed using the ratio of the mean model-based standard error to ESE, 95\% confidence-interval coverage, Type I error under $\delta=0$, and power under $\delta>0$. A standard-error ratio near one indicates agreement between estimated uncertainty and the observed variability of the estimates across replications. All hypothesis tests are two-sided Wald tests at $\alpha=0.05$, using the reference distributions described in Section~\ref{sec:vce}. Secondary outcomes are Type I error for the immediate level change, whose true value is zero in every condition; coverage of the baseline level of the fitted quantile; and bias in the estimated first autoregressive coefficient.

Because inflated Type I error can produce an apparent power advantage, power is also evaluated after size adjustment. For each method and covariance specification, the empirical 95th percentile of the absolute test statistic in the matching null condition is used as the critical value in the corresponding alternative condition. This permits power comparisons after calibrating each test to the same empirical rejection rate under the null. Monte Carlo uncertainty in size-adjusted power is estimated by jointly bootstrapping the null and alternative replications, using 1,000 bootstrap samples, thereby incorporating uncertainty in the estimated critical value.

Each simulation cell contains 500 replications. With this number, the Monte Carlo standard error (MCSE) is approximately 0.010 for a rejection probability of 0.05 or coverage of 0.95. MCSEs are reported with the results; for summaries averaged across conditions, the largest contributing cell-level MCSE is reported \citep{morris2019}.

All attempted replications are retained in the simulation output. A fit is considered usable for a particular covariance specification when optimization converges, $\widehat\beta_3$ is finite, and that specification returns a finite, positive variance estimate for $\widehat\beta_3$. Estimated AR stationarity is recorded as a diagnostic rather than used as an exclusion criterion. Failure rates and usable replication counts are recorded separately for each covariance specification.

Cell-specific random-number streams ensure reproducibility independently of parallel job assignment. All simulations are conducted in Stata 19 using the community-contributed commands \texttt{xtqregark} \citep{linden2026xtqregark} and \texttt{xtpraisk} \citep{linden2026xtpraisk}.

\section{Results}\label{sec:simresults}

\subsection{Computational performance and integrity}

The simulations were computationally stable. Of the 382,000 fitted specifications, 381,914 PW fits and 381,922 CO fits (both 99.98\%) converged and yielded finite estimates of $\beta_3$ with positive variance estimates under all six covariance estimators. Most unusable fits occurred in the panel-heterogeneity analysis. All 362,000 HAC fits and 338,000 LS fits were usable, except that truncated-kernel DK($k$) returned a non-positive variance for $\widehat\beta_3$ in 1,080 HAC fits (0.30\%), almost entirely under the oscillatory pattern. HAC results are therefore reported for the Bartlett-weighted DK(0) and DK(NW) estimators. Fitted stationarity was recorded rather than used as an exclusion criterion; 32 PW fits and no CO fits produced autoregressive estimates at the boundary of the stationarity region.

\subsection{Primary design: point estimation and inferential calibration}

Under correct specification, $\widehat\beta_3$ was approximately unbiased. For PW estimation, mean relative bias ranged from $-0.008$ to 0.008 across combinations of autoregressive pattern and $T$, and CO, HAC, and LS behaved similarly. Individual short-series cells showed larger departures under high persistence, but PW and CO relative bias remained within $\pm0.05$ throughout the mild-positive and oscillatory designs. With bias generally small, RMSE closely tracked ESE. PW had smaller RMSE than CO, particularly in short, persistent series: under high persistence at $T=30$, RMSE was 0.0942 for PW and 0.1346 for CO (Table~\ref{tab:res_est}). The difference narrowed to approximately 5\% at $T=200$. Because the covariance estimators are applied to the same fitted model, bias, ESE, and RMSE are identical across covariance specifications.

Inferential performance differed substantially (Table~\ref{tab:res_calib}). With independent panels, conventional and PCSE inference were well calibrated, with mean Type I error close to 0.05 and SE/ESE ratios close to one. DK(0) was mildly anticonservative at $T=30$ but approached the nominal level as $T$ increased. Positive-bandwidth DK showed greater short-series distortion: mean Type I error at $T=30$ was 0.123 for DK($k$), 0.173 for DK($2k$), and 0.153 for DK(NW), compared with 0.070 for DK(0).

Under homogeneous cross-panel dependence, conventional inference remained severely distorted as $T$ increased: mean Type I error was 0.237--0.253, and the SE/ESE ratio was approximately 0.60. Distortion also increased with panel size. PCSE provided the best calibration among the panel-robust estimators, with mean Type I error decreasing from 0.062 at $T=30$ to 0.052 at $T=200$. DK(0) approached PCSE with longer series, whereas positive-bandwidth DK remained more anticonservative.

The short-series penalty from positive bandwidths increased with autoregressive order (Table~\ref{tab:res_calib}, Panel C). Under homogeneous dependence at $T=30$, PCSE Type I error increased modestly from 0.056 for AR(1) to 0.069 for AR(3), whereas DK($2k$) increased from 0.135 to 0.251. Adding lagged score covariances after autoregressive modeling therefore did not improve calibration in these conditions.

\subsection{Raw and size-adjusted power}

Raw-power differences under cross-panel dependence largely reflected differences in empirical test size (Table~\ref{tab:res_power}). At $\delta=1.5$ and $T=30$, raw power ranged from 0.478 for PCSE to 0.618 for DK($2k$), while the conventional estimator reached 0.684. After cell-specific critical values equalized empirical size, power narrowed to 0.418--0.462. The same pattern occurred at $\delta=2.0$.

Differences diminished further with increasing $T$. At $T=200$, size-adjusted power ranged from 0.764 to 0.774 for $\delta=1.5$ and from 0.865 to 0.874 for $\delta=2.0$. Short-series differences were small relative to the Monte Carlo uncertainty of individual cells. Similar findings held with independent panels.

\subsection{Conditional-model misspecification}

Covariance adjustment did not compensate for an underfitted autoregressive model (Table~\ref{tab:res_misspec}, Panel A). When AR(2) was fitted as AR(1), Type I error for the conventional, PCSE, and DK(0) estimators remained elevated at $T=200$ (0.089--0.099), compared with 0.041--0.047 under correct specification. Positive-bandwidth DK performed worse rather than better, providing no support for the hypothesis that additional covariance lags would compensate for omitted autoregressive dynamics.

Underfitting AR(3) had little effect at $T=60$ but produced persistent over-rejection at $T=200$. Overfitting was less consequential: at $T=200$, Type I error for conventional, PCSE, and DK(0) inference was within 0.01 of that under correct specification. Positive-bandwidth DK nevertheless showed greater short-series distortion when an unnecessary lag was included. Mean relative bias in $\widehat\beta_3$ remained within $\pm0.035$ under every fitted order, despite these differences in calibration.

Omitted panel-specific baseline levels had milder consequences (Table~\ref{tab:res_misspec}, Panel B). Without panel indicators, the mean largest companion-matrix eigenvalue modulus increased to 0.58 when baseline levels spanned $h=0.5$ and 0.65 when they spanned $h=1.5$, compared with 0.53--0.56 when indicators were included. ESE increased modestly, but estimated standard errors increased more, producing conservative inference at $h=1.5$. Including panel indicators restored SE/ESE ratios close to one and Type I error close to the nominal level.

\subsection{Covariance-structure stress}

The covariance-stress analyses retained the specified conditional model while changing cross-panel dependence or innovation scale (Table~\ref{tab:res_stress}). With $N=10$ and $T=200$, PCSE Type I error was 0.054 under stable homogeneous dependence, 0.051 when pairwise innovation correlation increased from 0.20 to 0.50, and 0.058 when innovation scale doubled. Coverage remained close to 0.95. PCSE therefore showed no systematic underestimation of uncertainty under either change examined here. DK(0) also remained well calibrated, whereas positive-bandwidth DK was mildly anticonservative. Conventional inference substantially underestimated uncertainty under all three conditions.

Heterogeneous cross-panel dependence was more challenging, particularly with shorter series. At average correlation 0.50 and $T=60$, PCSE Type I error reached 0.071--0.082, compared with 0.080--0.086 for DK(0) and 0.106--0.145 for positive-bandwidth DK. Calibration improved with increasing $T$, although PCSE Type I error remained 0.066 for $N=20$ at $T=200$. Conventional inference deteriorated sharply as panel size and dependence increased, with Type I error remaining near 0.50 under the strongest condition.

\subsection{Comparison of estimation approaches}

PW and CO estimation with PCSE produced mean Type I error close to 0.05 across the autoregressive patterns and series lengths (Table~\ref{tab:res_est}). Quantile regression relying solely on HAC inference was less well calibrated. With DK(0), Type I error remained elevated under positive serial dependence but was markedly conservative under the oscillatory pattern. DK(NW) reduced over-rejection as $T$ increased, but did not eliminate it: under high persistence, Type I error decreased from 0.379 at $T=30$ to 0.186 at $T=200$.

LS also over-rejected in short series, particularly under positive persistence, but approached nominal calibration with increasing $T$. Under high persistence at $T=30$, its Type I error was 0.145, and bias in the first autoregressive coefficient was $-0.055$, compared with $-0.023$ for CO and 0.005 for PW. The ordering differed under oscillatory dependence, where PW had the largest AR-coefficient bias in magnitude. Bias diminished as $T$ increased.

With normal innovations, where the conditional mean and median coincide, LS had the smallest RMSE in every condition. HAC point estimation had slightly smaller RMSE than PW under positive dependence but larger RMSE under oscillatory dependence. Its apparent raw-power advantage largely disappeared after size adjustment. At $\delta=1.5$ and $T=30$, size-adjusted power was 0.480 for LS, 0.450 for PW, 0.412 for CO, and 0.401 for HAC. Across $T$ and $\delta$, LS retained a 2--4 percentage-point advantage over PW, while PW retained a 2--6 percentage-point advantage over CO.

Secondary outcomes showed that calibration depended on the parameter. For the immediate level change, PW and CO with PCSE had Type I error close to nominal, whereas DK(0) was more anticonservative than for the slope change at $T=30$ (0.133--0.136). Baseline-quantile coverage was 0.935--0.950 for PW and 0.936--0.951 for CO with PCSE, compared with 0.734--0.880 for HAC inference.

\subsection{Error distribution and fitted quantile}

PW and CO with PCSE performed similarly across normal, $t_3$, and centered $\chi^2_4$ innovations at $\tau=0.25$, 0.50, and 0.75 (Table~\ref{tab:res_dist}). PW Type I error ranged from 0.039 to 0.070 at $T=60$ and from 0.042 to 0.062 at $T=200$. The largest departures occurred at $\tau=0.75$ in short series, particularly for CO under skewed innovations. In short series, baseline-quantile coverage was also lowest at the upper quantile under heavy-tailed and skewed innovations. Relative bias in $\widehat\beta_3$ remained within $\pm0.06$.

HAC inference over-rejected under every distribution and quantile, with Type I error of 0.206--0.244 at $T=60$ and 0.132--0.154 at $T=200$. At the median, LS showed the same short-series over-rejection observed in the primary design, approaching nominal calibration at $T=200$. The alternative innovation distributions therefore did not change the principal ordering of the methods.

\section{Empirical example}\label{sec:example}

\subsection{Background and data}

In July 2008, the Bay Area Air Quality Management District adopted a wood-burning rule prohibiting residential burning on Winter Spare the Air alert days, beginning November 1, 2008, during the November--February season \citep{baaqmd2008}. The analysis examines whether winter PM$_{2.5}$ concentrations declined following the rule, using non-winter months as a within-county comparison.

Daily county-level mean PM$_{2.5}$ concentrations ($\mu$g/m$^3$), derived from the US Environmental Protection Agency's Downscaler model, were obtained from the CDC's National Environmental Public Health Tracking Network and averaged within each county and calendar month \citep{cdc2026}. The data cover the nine San Francisco Bay Area counties from January 2001 through December 2022, yielding a balanced panel of 2{,}376 county--months, with 94 pre-intervention and 170 post-intervention months per county.

The data combine right-skewed concentrations, serial dependence within counties, and strong contemporaneous dependence across counties. Episodic wildfire smoke produces unusually high concentrations, motivating examination of the median and upper quantiles alongside the mean. The average pairwise residual correlation from a preliminary model was approximately 0.95, indicating that the counties provide substantially less independent information than their number alone suggests.

\subsection{Model specification}

The deterministic component of the quantile-AR($k$) model is specified as
\begin{equation}\label{eq:pm25}
\mu_{it}(\tau) = \alpha_i(\tau) + \sum_{m=2}^{12}\gamma_m(\tau)M_{mt} + \beta_1(\tau)t + \beta_2(\tau)X_t + \beta_3(\tau)X_t(t-t_0) + \beta_4(\tau)X_tW_t,
\end{equation}
where $\alpha_i$ are county intercepts, $M_{mt}$ are month-of-year indicators, $X_t$ identifies the period beginning in November 2008, and $W_t$ identifies November--February. Time is indexed from January 2001. The autoregressive component is specified as in (\ref{eq:model})--(\ref{eq:condq}).

Here, $\beta_1$ is the pre-intervention trend, while $\beta_2$ and $\beta_3$ represent the post-intervention changes in level and trend common to all months. The primary parameter, $\beta_4$, represents the additional winter-specific level change relative to non-winter months. This extends the segmented interrupted time series model to distinguish a winter-specific change from changes shared across seasons \citep{linden2015,linden2017}. Interpreting $\beta_4$ as an intervention effect requires that other contemporaneous changes do not differentially affect winter concentrations.

Models were estimated at the median, 75th percentile, and 90th percentile using PW-type estimation with PCSE. A corresponding PW linear-regression model was fitted for the mean \citep{beck1995,linden2026xtpraisk}. At the median, the AR(1) coefficient was 0.297 (SE 0.074). Adding a second lag produced a negligible coefficient ($\widehat\rho_2=0.018$, $p=0.850$) and little change in the winter-specific estimate ($-3.095$ versus $-3.043$). The AR(1) transformation reduced lag-1 residual autocorrelation from 0.238 to $-0.062$; AR(1) errors were therefore used throughout.

\subsection{Results}

\subsubsection{Intervention-associated changes}

At the median, the winter-specific level change was $-3.04$ $\mu$g/m$^3$ (95\% CI $-4.81$ to $-1.27$; $p=0.001$; Table~\ref{tab:main}). There was no evidence of a common change in level or trend across all months. Winter-specific reductions were also estimated at the 75th percentile ($-2.59$), 90th percentile ($-2.86$), and mean ($-2.43$), each statistically significant at the 5\% level.

\begin{figure}[p]
\centering
\includegraphics[width=\textwidth]{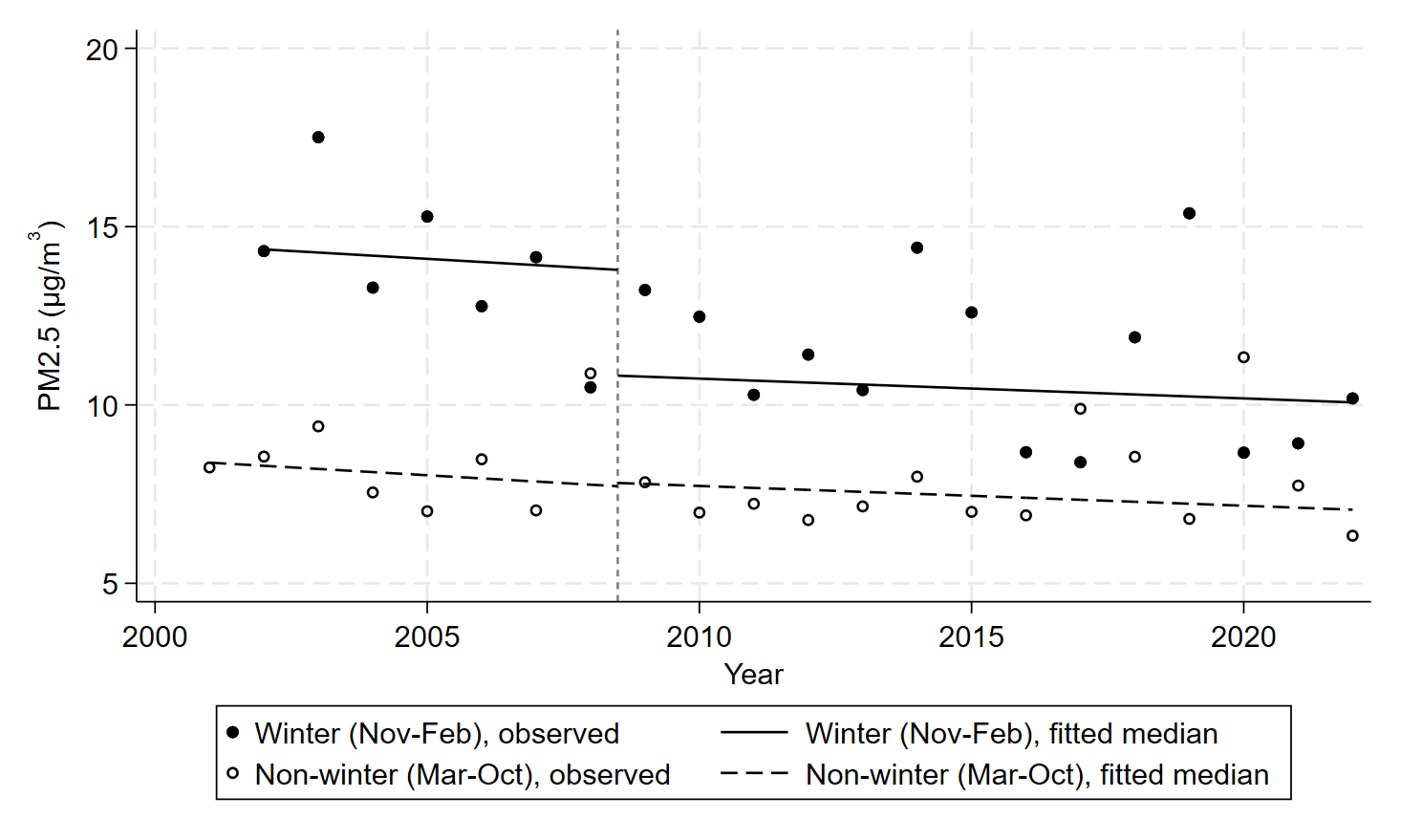}
\caption{Observed and fitted median PM$_{2.5}$ in winter (November--February) and non-winter (March--October) months, nine Bay Area counties, 2001--2022. Points are annual averages of the monthly median across counties; lines are the fitted medians from the \texttt{xtqregark} model averaged in the same way. The vertical line marks the start of the wood-burning curtailment in November 2008.}
\label{fig:pm25}
\end{figure}

Figure~\ref{fig:pm25} displays observed and fitted concentrations separately for winter and non-winter months. The fitted winter series declines at the intervention, whereas the non-winter series shows little change.

\subsubsection{Sensitivity to estimation and covariance choices}

At the median, PCSE and DK with one lag produced similar standard errors, 0.898 and 0.864, respectively (Table~\ref{tab:se}). CO-type estimation gave a similar winter-specific estimate ($-2.97$), while quantile regression without an autoregressive-error model and with DK inference estimated a reduction of $-3.48$ \citep{cochrane1949,driscoll1998}.

In contrast, the conventional standard error was 0.215, approximately one-quarter of the PCSE value. Accounting for cross-panel dependence therefore substantially increased the estimated uncertainty, even after serial dependence within counties had been modeled.

\subsubsection{Sensitivity to wildfire smoke and seasonal specification}

Excluding October 2017, November 2018, and September 2020---the three selected wildfire-smoke months---changed the median estimate by less than 2\%, from $-3.04$ to $-2.99$ (Table~\ref{tab:sens}). The mean estimate changed from $-2.43$ to $-2.79$, and its standard error declined from 0.99 to 0.74. The 90th-percentile estimate was also stable, changing from $-2.86$ to $-2.96$. These results indicate that the median estimate was less sensitive than the mean estimate to the selected extreme months.

Replacing month-of-year indicators with two Fourier harmonics reduced the estimated winter-specific change at the median to $-1.37$ ($p=0.112$), with similar attenuation at the 75th percentile and mean. The estimated association was therefore sensitive to the seasonal specification. Because the parameter of interest distinguishes winter from non-winter changes, adequately representing the seasonal pattern is particularly important.

\section{Discussion}\label{sec:discussion}

This study extends quantile regression with higher-order autoregressive errors to panel data and provides inference that accommodates contemporaneous cross-panel dependence. PW estimation with PCSE offered the most favorable combination of precision and inferential calibration in the designs examined. Its advantage over CO was greatest in short, persistent series, while its advantage over quantile regression relying solely on HAC inference concerned calibration rather than uniformly better point estimation. These findings extend previous comparisons of autoregressive modeling and covariance adjustment in linear and beta-regression panel models \citep{linden2026praiskpanel,linden2026xtbetark}.

\subsection{Estimation and covariance choices}

Retaining transformed initial observations improved PW precision relative to CO, particularly when the series was short and persistent. In those conditions, discarding initial observations removes a larger share of the available information, while quasi-differencing leaves limited variation in slowly changing regressors. The advantage diminished with increasing series length, consistent with the declining contribution of the initial observations to the estimation criterion \citep{praiswinsten1954,vougas2021}. This is a finite-sample finding: Theorem~\ref{thm:pw} establishes first-order equivalence, not a general efficiency advantage for PW.

The covariance comparison demonstrates that modeling within-panel serial dependence does not remove the need to account for cross-panel dependence. Standard errors that ignored the latter remained inadequate even with longer series. PCSE generally calibrated uncertainty better than DK(0) when temporal information was limited, while the difference narrowed as $T$ increased. The additional structure imposed by PCSE therefore offered a finite-sample advantage in these designs, consistent with its motivation in linear CSTS regression and its extension to panel beta regression \citep{beck1995,linden2026xtbetark}.

Positive DK bandwidths did not improve inference after correct autoregressive specification. Under the joint-history conditional quantile restriction, the aggregate scores are martingale differences, so lagged score covariances are unnecessary for the limiting covariance. Estimating them nevertheless introduced a short-series calibration cost, especially at higher AR orders. This does not make positive-bandwidth DK generally inappropriate: temporal score covariances remain relevant when serial dependence persists in the estimating contributions \citep{driscoll1998}.

That distinction explains why ordinary quantile regression relying solely on HAC inference requires separate consideration. Its estimating contributions retained serial dependence, making DK(0) inadequate. The Newey--West bandwidth rule reduced but did not eliminate over-rejection under positive persistence, and much of the apparent power advantage disappeared after size adjustment. These conclusions concern the kernels, bandwidths, and designs examined, not all HAC procedures. They complement the development of quantile HAC and panel quantile inference with common shocks by identifying conditions in which explicit autoregressive modeling performed better \citep{galvao2024,chiang2026}.

LS had the smallest RMSE under normal innovations, but its efficiency advantage did not ensure calibrated short-series inference. Its estimated first AR coefficient was more negatively biased than PW's under high persistence, providing one possible explanation for the contrast. Although the quantile covariance estimators account jointly for regression and AR estimation, that distinction has no first-order effect under the orthogonality conditions in Remark~\ref{rem:block}; higher-order contributions were not isolated. Quantile regression is therefore not a universally more efficient replacement for linear regression. Its principal value is the ability to address questions about the median and other conditional quantiles rather than only the mean \citep{koenker1978,koenker2005}.

\subsection{Model specification and practical implications}

The misspecification analyses distinguish covariance robustness from conditional-model adequacy. Underfitting the autoregressive process produced persistent inferential distortion despite small intervention-slope bias, and additional DK lags did not compensate. Omitting panel-specific baseline levels had a different effect: fitted persistence increased, precision declined modestly, and inference became conservative. An autoregressive component can therefore absorb omitted between-panel variation without producing the same inferential consequences as omitted temporal dynamics.

The covariance-stress analyses also qualify the PCSE recommendation. Its favorable performance extended to the tested changes in correlation and scale, but stronger heterogeneous dependence weakened short-series calibration. Increasing the number of correlated panels did not provide the benefit expected from additional independent units. The relevant information for inference depends on the dependence structure and temporal replication, not simply the total observation count.

For applications resembling these designs, PW with PCSE provides a reasonable starting point. The conditional model should first represent relevant panel differences, trends, seasonal patterns, and intervention terms. Residual autocorrelation and sensitivity to plausible AR orders should then be assessed before selecting the covariance specification. CO provides a sensitivity analysis for the treatment of initial observations, while DK(0) provides a less-structured covariance comparison. Material differences between PCSE and DK(0) should be reported and interpreted in light of their assumptions rather than resolved mechanically in favor of either estimator.

\subsection{Empirical application}

The PM$_{2.5}$ application illustrates how these choices affect an intervention analysis. Accounting for cross-panel dependence substantially increased estimated uncertainty even after within-county serial dependence had been modeled. The winter-specific reduction was similar under PW and CO and remained evident with DK inference. The median estimate was also less sensitive than the mean estimate to excluding selected wildfire-smoke months.

Seasonal specification was more consequential than the principal estimation and covariance choices: the association weakened when month-of-year indicators were replaced by Fourier terms. Because the intervention parameter distinguishes winter from non-winter changes, this sensitivity is central to its interpretation. Agreement across dependence-adjustment methods therefore does not establish the adequacy of the deterministic model or a causal intervention effect. Other changes that differentially affected winter concentrations remain possible explanations.

\subsection{Limitations and future research}

Several limitations define the scope of the findings. The primary simulations used balanced panels, common intervention timing, AR orders no higher than three, panel sizes of 10 and 20, and series lengths from 30 to 200. Unbalanced panels and gaps are accommodated by the estimators but were not evaluated directly. Performance was assessed primarily for the intervention slope change; the greater short-series over-rejection of DK(0) for the immediate level change demonstrates that calibration need not transfer across parameters. The common-shock dependence designs also do not encompass spatial, network, or other structured forms of cross-panel dependence.

The focused analyses examined selected departures from the conditional-model and covariance assumptions rather than an exhaustive set. Further work could evaluate panel-specific autoregressive coefficients, higher AR orders, irregular observation schedules, missingness, and alternative temporal and cross-panel dependence structures. Growing-bandwidth DK remains outside the covariance-consistency theorem, and uncertainty for the reported baseline quantile is implemented as an approximation, as detailed in Supplement~\ref{app:base}.

\section{Conclusion}\label{sec:conclusion}

Quantile regression with autoregressive errors provides a framework for examining the median and other conditional quantiles in panel data with serial and contemporaneous cross-panel dependence. In the designs examined, PW estimation improved precision relative to CO estimation, particularly in short, persistent series, while PCSE generally provided the best finite-sample inferential calibration. Conventional standard errors were inadequate under cross-panel dependence, and adding lagged score covariances after correctly specifying the autoregressive model generally worsened short-series calibration. The apparent power advantage of quantile regression relying solely on HAC inference largely disappeared after accounting for differences in Type I error.

Reliable inference requires attention to both the conditional model and the covariance estimator. Neither covariance adjustment nor agreement across estimators compensates for omitted dynamics or an inadequate deterministic specification. The proposed methods, implemented in the community-contributed Stata package \texttt{xtqregark}, extend the available tools for evaluating changes across the outcome distribution while addressing dependence within and between panels.

\bibliographystyle{plainnat}
\bibliography{xtqregark}

\clearpage
\begin{table}[p]
\centering
\begin{threeparttable}
\caption{Simulation study design: primary design and focused analyses}
\label{tab:design}
\footnotesize
\setlength{\tabcolsep}{4pt}
\begin{tabular}{p{2.2cm}p{2.3cm}p{2.6cm}p{1.6cm}p{1.1cm}p{3.5cm}r}
\toprule
Analysis & Purpose & Design dimensions & Dynamics & Effect $\delta$ & Dependence / additional variation & Cells \\
\midrule
Primary & Performance under correct specification & $N=10,20$; $T=30,60,100,200$; $k=1,2,3$ & Mild, oscillatory, high & 0, 1.5, 2.0 & None; homogeneous $\rho_x=0.20$ & 432 \\
AR misspecification & Under-, correct-, overfitting & $N=10$; $T=60,200$; $k=1,2,3$ & Moderate, high & 0, 1.5 & Independent; fit $k-1$, $k$, $k+1$ as applicable & 24 \\
Panel heterogeneity & Omitted vs.\ modeled panel effects & $N=10$; $T=60,200$; $k=1,2$ & Mild, high & 0, 1.5 & Independent; baseline levels spanning $h=0.5$ or $1.5$; without/with panel indicators & 32 \\
PCSE restriction & Time-varying score covariance & $N=10$; $T=200$; $k=1,2,3$ & Mild, high & 0, 1.5 & Homogeneous $\rho_x=0.20$: stable; $\rho_x$ 0.20 to 0.50; scale doubled & 36 \\
Heterogeneous dependence & Unequal factor loadings & $N=10,20$; $T=60,200$; $k=1,2,3$ & Mild, high & 0, 1.5 & Heterogeneous $\rho_x=0.20, 0.50$ & 96 \\
Distribution and quantile & Error distribution and fitted quantile & $N=10$; $T=60,200$; $k=1$ & Mild, high & 0, 1.5 & Homogeneous $\rho_x=0.20$; normal, $t_3$, $\chi^2_4$; $\tau=0.25,0.5,0.75$ & 24 \\
\bottomrule
\end{tabular}
\begin{tablenotes}\footnotesize
\item Note: Each cell contained 500 replications. The primary design and five focused analyses comprised 644 cells and 322,000 generated datasets. Multiple fitted specifications in the AR-order, panel-heterogeneity, and distribution-and-quantile analyses yielded 382,000 fitted specifications, each estimated by PW and CO with six covariance estimators. HAC inference was applied to the 362,000 specifications at the true AR order, and LS estimation to the 338,000 of those at the median. $\delta$ is the cumulative change in level at the final period, in units of the innovation standard deviation. $\rho_x$ denotes the pairwise innovation correlation under homogeneous loadings and the average pairwise innovation correlation under heterogeneous loadings.
\end{tablenotes}
\end{threeparttable}
\end{table}

\begin{table}[p]
\centering
\begin{threeparttable}
\caption{Primary design: inferential calibration under correct specification (null cells, $\delta=0$)}
\label{tab:res_calib}
\footnotesize
\setlength{\tabcolsep}{5pt}
\begin{tabular}{lcccccc}
\toprule
 & Conv. & PCSE & DK(0) & DK($k$) & DK($2k$) & DK(NW) \\
\midrule
\multicolumn{7}{l}{\textit{Panel A. Type I error}} \\
\multicolumn{7}{l}{\quad Independent panels} \\
\quad $T=30$ & 0.048 & 0.049 & 0.070 & 0.123 & 0.173 & 0.153 \\
 & [0.02, 0.07] & [0.02, 0.08] & [0.04, 0.10] & [0.06, 0.17] & [0.09, 0.25] & [0.13, 0.18] \\
\quad $T=60$ & 0.046 & 0.045 & 0.057 & 0.086 & 0.118 & 0.100 \\
 & [0.03, 0.06] & [0.03, 0.06] & [0.04, 0.07] & [0.05, 0.11] & [0.07, 0.17] & [0.08, 0.14] \\
\quad $T=100$ & 0.051 & 0.048 & 0.053 & 0.071 & 0.090 & 0.090 \\
 & [0.04, 0.07] & [0.04, 0.07] & [0.03, 0.08] & [0.05, 0.11] & [0.06, 0.12] & [0.07, 0.12] \\
\quad $T=200$ & 0.049 & 0.048 & 0.052 & 0.059 & 0.070 & 0.069 \\
 & [0.03, 0.07] & [0.03, 0.06] & [0.04, 0.07] & [0.05, 0.09] & [0.05, 0.10] & [0.05, 0.09] \\
\multicolumn{7}{l}{\quad Homogeneous dependence ($\rho_x=0.20$)} \\
\quad $T=30$ & 0.253 & 0.062 & 0.085 & 0.145 & 0.197 & 0.172 \\
 & [0.14, 0.34] & [0.04, 0.09] & [0.05, 0.13] & [0.08, 0.20] & [0.10, 0.27] & [0.13, 0.20] \\
\quad $T=60$ & 0.237 & 0.055 & 0.062 & 0.091 & 0.122 & 0.107 \\
 & [0.16, 0.32] & [0.03, 0.07] & [0.03, 0.08] & [0.05, 0.13] & [0.07, 0.17] & [0.08, 0.13] \\
\quad $T=100$ & 0.248 & 0.055 & 0.060 & 0.079 & 0.099 & 0.099 \\
 & [0.17, 0.33] & [0.03, 0.08] & [0.04, 0.08] & [0.05, 0.11] & [0.07, 0.13] & [0.07, 0.12] \\
\quad $T=200$ & 0.247 & 0.052 & 0.053 & 0.062 & 0.072 & 0.073 \\
 & [0.18, 0.32] & [0.03, 0.07] & [0.04, 0.07] & [0.05, 0.09] & [0.05, 0.10] & [0.05, 0.09] \\
\addlinespace
\multicolumn{7}{l}{\textit{Panel B. SE/ESE ratio}} \\
\multicolumn{7}{l}{\quad Independent panels} \\
\quad $T=30$ & 1.04 & 1.01 & 0.95 & 0.81 & 0.72 & 0.75 \\
 & [0.97, 1.11] & [0.93, 1.08] & [0.88, 1.04] & [0.69, 0.95] & [0.58, 0.86] & [0.69, 0.82] \\
\quad $T=60$ & 1.03 & 1.02 & 0.98 & 0.90 & 0.83 & 0.86 \\
 & [0.97, 1.10] & [0.96, 1.08] & [0.92, 1.07] & [0.82, 1.01] & [0.73, 0.96] & [0.81, 0.92] \\
\quad $T=100$ & 1.02 & 1.02 & 1.00 & 0.95 & 0.90 & 0.90 \\
 & [0.96, 1.09] & [0.96, 1.09] & [0.93, 1.08] & [0.88, 1.05] & [0.82, 1.01] & [0.84, 0.95] \\
\quad $T=200$ & 1.00 & 1.01 & 1.00 & 0.97 & 0.95 & 0.95 \\
 & [0.95, 1.06] & [0.96, 1.06] & [0.96, 1.06] & [0.92, 1.03] & [0.88, 0.99] & [0.91, 0.99] \\
\multicolumn{7}{l}{\quad Homogeneous dependence ($\rho_x=0.20$)} \\
\quad $T=30$ & 0.60 & 0.95 & 0.91 & 0.78 & 0.70 & 0.73 \\
 & [0.49, 0.75] & [0.87, 1.08] & [0.83, 1.06] & [0.68, 0.97] & [0.58, 0.88] & [0.66, 0.82] \\
\quad $T=60$ & 0.61 & 0.99 & 0.97 & 0.90 & 0.83 & 0.86 \\
 & [0.51, 0.70] & [0.94, 1.03] & [0.92, 1.03] & [0.84, 0.98] & [0.74, 0.94] & [0.81, 0.90] \\
\quad $T=100$ & 0.60 & 0.99 & 0.98 & 0.93 & 0.89 & 0.89 \\
 & [0.50, 0.72] & [0.92, 1.06] & [0.92, 1.06] & [0.87, 1.01] & [0.81, 0.98] & [0.83, 0.96] \\
\quad $T=200$ & 0.60 & 0.99 & 0.99 & 0.97 & 0.94 & 0.94 \\
 & [0.50, 0.72] & [0.92, 1.07] & [0.92, 1.06] & [0.89, 1.05] & [0.86, 1.03] & [0.88, 1.00] \\
\addlinespace
\multicolumn{7}{l}{\textit{Panel C. Type I error by AR order, homogeneous dependence, $T=30$}} \\
\quad $k=1$ & 0.236 & 0.056 & 0.079 & 0.105 & 0.135 & 0.161 \\
\quad $k=2$ & 0.263 & 0.060 & 0.087 & 0.145 & 0.204 & 0.173 \\
\quad $k=3$ & 0.260 & 0.069 & 0.090 & 0.184 & 0.251 & 0.184 \\
\bottomrule
\end{tabular}
\begin{tablenotes}\footnotesize
\item Note: PW estimation. Conv., conventional covariance estimator. Entries in Panels A and B are means over the 18 null cells at each combination of dependence and $T$ ($k=1,2,3$; three persistence patterns; $N=10,20$), with the range across those cells in brackets. Panel C averages over persistence patterns and $N$ (6 cells per row). SE/ESE is the mean model-based standard error of $\widehat\beta_3$ divided by its empirical standard deviation. The largest cell-level Monte Carlo standard error is approximately 0.021 for Type I error.
\end{tablenotes}
\end{threeparttable}
\end{table}

\begin{table}[p]
\centering
\begin{threeparttable}
\caption{Primary design: raw and size-adjusted power under homogeneous cross-panel dependence ($\rho_x=0.20$)}
\label{tab:res_power}
\footnotesize
\setlength{\tabcolsep}{5pt}
\begin{tabular}{llcccccc}
\toprule
 & & Conv. & PCSE & DK(0) & DK($k$) & DK($2k$) & DK(NW) \\
\midrule
\multicolumn{8}{l}{$\delta=1.5$} \\
\quad $T=30$ & Raw & 0.684 & 0.478 & 0.505 & 0.570 & 0.618 & 0.601 \\
 & Size-adjusted & 0.462 & 0.450 & 0.438 & 0.424 & 0.418 & 0.422 \\
\quad $T=60$ & Raw & 0.748 & 0.569 & 0.582 & 0.614 & 0.643 & 0.631 \\
 & Size-adjusted & 0.564 & 0.559 & 0.556 & 0.545 & 0.537 & 0.542 \\
\quad $T=100$ & Raw & 0.817 & 0.653 & 0.655 & 0.676 & 0.692 & 0.693 \\
 & Size-adjusted & 0.636 & 0.637 & 0.631 & 0.620 & 0.614 & 0.613 \\
\quad $T=200$ & Raw & 0.894 & 0.782 & 0.782 & 0.791 & 0.798 & 0.798 \\
 & Size-adjusted & 0.773 & 0.774 & 0.771 & 0.772 & 0.765 & 0.764 \\
\multicolumn{8}{l}{$\delta=2.0$} \\
\quad $T=30$ & Raw & 0.768 & 0.586 & 0.610 & 0.671 & 0.708 & 0.695 \\
 & Size-adjusted & 0.569 & 0.561 & 0.543 & 0.527 & 0.524 & 0.531 \\
\quad $T=60$ & Raw & 0.842 & 0.684 & 0.693 & 0.722 & 0.750 & 0.738 \\
 & Size-adjusted & 0.681 & 0.674 & 0.666 & 0.654 & 0.646 & 0.651 \\
\quad $T=100$ & Raw & 0.893 & 0.767 & 0.771 & 0.787 & 0.804 & 0.805 \\
 & Size-adjusted & 0.757 & 0.752 & 0.750 & 0.740 & 0.732 & 0.731 \\
\quad $T=200$ & Raw & 0.954 & 0.882 & 0.882 & 0.888 & 0.891 & 0.892 \\
 & Size-adjusted & 0.874 & 0.874 & 0.872 & 0.872 & 0.866 & 0.865 \\
\bottomrule
\end{tabular}
\begin{tablenotes}\footnotesize
\item Note: PW estimation. Conv., conventional covariance estimator. Entries are averaged over 18 cells at each combination of $\delta$ and $T$ ($k=1,2,3$; three persistence patterns; $N=10,20$). Size-adjusted power uses, for each cell and covariance estimator, the empirical 95th percentile of $|t|$ in the matching null cell as the critical value. The largest cell-level Monte Carlo standard error is approximately 0.022 for raw power and 0.062 for size-adjusted power (joint bootstrap).
\end{tablenotes}
\end{threeparttable}
\end{table}

\begin{table}[p]
\centering
\begin{threeparttable}
\caption{Conditional-model misspecification: AR order (Panel A) and panel-specific baseline levels (Panel B)}
\label{tab:res_misspec}
\footnotesize
\setlength{\tabcolsep}{4pt}
\begin{tabular}{lllccccccc}
\toprule
\multicolumn{10}{l}{\textit{Panel A. AR-order misspecification (independent panels, $N=10$)}} \\
 & & & & \multicolumn{6}{c}{Type I error} \\
\cmidrule(lr){5-10}
True $k$ & $T$ & Fit & Rel. bias & Conv. & PCSE & DK(0) & DK($k$) & DK($2k$) & DK(NW) \\
\midrule
1 & 60 & $k$ & $-0.022$ & 0.047 & 0.041 & 0.051 & 0.063 & 0.078 & 0.095 \\
1 & 60 & $k+1$ & $-0.021$ & 0.058 & 0.047 & 0.061 & 0.087 & 0.109 & 0.097 \\
1 & 200 & $k$ & $-0.015$ & 0.050 & 0.050 & 0.055 & 0.060 & 0.060 & 0.069 \\
1 & 200 & $k+1$ & $-0.013$ & 0.049 & 0.044 & 0.052 & 0.060 & 0.065 & 0.065 \\
2 & 60 & $k-1$ & $+0.024$ & 0.075 & 0.066 & 0.074 & 0.110 & 0.120 & 0.136 \\
2 & 60 & $k$ & $+0.011$ & 0.042 & 0.038 & 0.053 & 0.091 & 0.117 & 0.105 \\
2 & 60 & $k+1$ & $+0.007$ & 0.043 & 0.039 & 0.060 & 0.105 & 0.140 & 0.105 \\
2 & 200 & $k-1$ & $+0.010$ & 0.099 & 0.089 & 0.090 & 0.124 & 0.120 & 0.125 \\
2 & 200 & $k$ & $+0.008$ & 0.047 & 0.041 & 0.041 & 0.056 & 0.058 & 0.058 \\
2 & 200 & $k+1$ & $+0.012$ & 0.050 & 0.042 & 0.045 & 0.060 & 0.070 & 0.064 \\
3 & 60 & $k-1$ & $+0.029$ & 0.058 & 0.048 & 0.063 & 0.113 & 0.143 & 0.133 \\
3 & 60 & $k$ & $+0.027$ & 0.047 & 0.035 & 0.058 & 0.100 & 0.132 & 0.100 \\
3 & 60 & $k+1$ & $+0.034$ & 0.049 & 0.039 & 0.056 & 0.105 & 0.143 & 0.099 \\
3 & 200 & $k-1$ & $-0.015$ & 0.087 & 0.086 & 0.094 & 0.126 & 0.134 & 0.134 \\
3 & 200 & $k$ & $+0.011$ & 0.058 & 0.059 & 0.068 & 0.082 & 0.094 & 0.086 \\
3 & 200 & $k+1$ & $+0.010$ & 0.053 & 0.053 & 0.062 & 0.079 & 0.098 & 0.079 \\
\midrule
\multicolumn{10}{l}{\textit{Panel B. Panel-specific baseline levels (independent panels, $N=10$)}} \\
 & & & & \multicolumn{3}{c}{SE/ESE} & \multicolumn{3}{c}{Type I error} \\
\cmidrule(lr){5-7}\cmidrule(lr){8-10}
$h$; $T$ & FE & Max.\ root & ESE infl. & Conv. & PCSE & DK(0) & Conv. & PCSE & DK(0) \\
\midrule
0.5; 60 & No & 0.576 & 1.02 & 1.06 & 1.06 & 1.01 & 0.042 & 0.040 & 0.052 \\
 & Yes & 0.529 & 1 (ref.) & 0.99 & 1.01 & 0.97 & 0.053 & 0.051 & 0.064 \\
0.5; 200 & No & 0.579 & 1.02 & 1.02 & 1.03 & 1.02 & 0.055 & 0.055 & 0.059 \\
 & Yes & 0.558 & 1 (ref.) & 0.99 & 1.01 & 1.00 & 0.053 & 0.050 & 0.054 \\
1.5; 60 & No & 0.653 & 1.08 & 1.15 & 1.15 & 1.08 & 0.028 & 0.028 & 0.040 \\
 & Yes & 0.528 & 1 (ref.) & 0.98 & 1.00 & 0.96 & 0.064 & 0.053 & 0.065 \\
1.5; 200 & No & 0.650 & 1.08 & 1.12 & 1.12 & 1.10 & 0.029 & 0.025 & 0.033 \\
 & Yes & 0.557 & 1 (ref.) & 0.98 & 1.00 & 0.99 & 0.054 & 0.052 & 0.056 \\
\bottomrule
\end{tabular}
\begin{tablenotes}\footnotesize
\item Note: PW estimation. Conv., conventional covariance estimator. Panel A: fitted order $k-1$ (underfit), $k$ (correct), or $k+1$ (overfit); entries average over moderate and high persistence (2 cells per row). Relative bias is $(\widehat\beta_3-\beta_3)/\beta_3$ at $\delta=1.5$ with PCSE; Type I error is at $\delta=0$. Panel B: rows are defined by the range of baseline panel levels, $h$, in innovation standard deviations, and $T$, fitted without and with panel indicators (FE). Max.\ root is the mean of the largest eigenvalue modulus of the fitted AR companion matrix (equal to $|\widehat\rho_1|$ for AR(1)), a scalar summary of fitted persistence. ESE infl.\ is ESE(no FE)/ESE(FE): the empirical standard deviation of $\widehat\beta_3$ without panel indicators divided by that with panel indicators, for the same generated datasets. SE/ESE averages over $\delta=0,1.5$; entries average over $k=1,2$ and two persistence patterns. The largest cell-level Monte Carlo standard error for Type I error is approximately 0.017 in Panel A and 0.013 in Panel B.
\end{tablenotes}
\end{threeparttable}
\end{table}

\begin{table}[p]
\centering
\begin{threeparttable}
\caption{Covariance-structure stress: changes in dependence and error scale at the intervention (Panel A) and heterogeneous cross-panel dependence (Panel B)}
\label{tab:res_stress}
\footnotesize
\setlength{\tabcolsep}{4pt}
\begin{tabular}{llcccccccc}
\toprule
\multicolumn{10}{l}{\textit{Panel A. Changes at the intervention (homogeneous dependence, $N=10$, $T=200$)}} \\
 & & \multicolumn{4}{c}{SE/ESE} & \multicolumn{4}{c}{Coverage} \\
\cmidrule(lr){3-6}\cmidrule(lr){7-10}
Variant & $\delta$ & Conv. & PCSE & DK(0) & DK($k$) & Conv. & PCSE & DK(0) & DK($k$) \\
\midrule
Stable & 0 (null) & 0.67 & 0.98 & 0.98 & 0.96 & 0.802 & 0.946 & 0.945 & 0.934 \\
 & 1.5 & 0.66 & 0.98 & 0.98 & 0.95 & 0.806 & 0.950 & 0.947 & 0.939 \\
$\rho_x$ 0.20 to 0.50 & 0 (null) & 0.57 & 1.02 & 1.01 & 0.99 & 0.730 & 0.949 & 0.947 & 0.940 \\
 & 1.5 & 0.57 & 1.01 & 1.00 & 0.98 & 0.735 & 0.949 & 0.949 & 0.941 \\
Scale doubled & 0 (null) & 0.58 & 0.98 & 0.98 & 0.95 & 0.730 & 0.942 & 0.940 & 0.931 \\
 & 1.5 & 0.59 & 1.00 & 1.00 & 0.97 & 0.737 & 0.947 & 0.943 & 0.935 \\
\midrule
\multicolumn{10}{l}{\textit{Panel B. Heterogeneous cross-panel dependence: Type I error ($\delta=0$)}} \\
$\rho_x$ & $N$ & $T$ & Conv. & PCSE & DK(0) & DK($k$) & DK($2k$) & DK(NW) & \\
\midrule
0.20 & 10 & 60 & 0.188 & 0.059 & 0.069 & 0.100 & 0.127 & 0.114 & \\
0.20 & 10 & 200 & 0.183 & 0.046 & 0.052 & 0.060 & 0.066 & 0.067 & \\
0.20 & 20 & 60 & 0.300 & 0.063 & 0.070 & 0.101 & 0.124 & 0.114 & \\
0.20 & 20 & 200 & 0.290 & 0.052 & 0.054 & 0.061 & 0.069 & 0.068 & \\
0.50 & 10 & 60 & 0.362 & 0.071 & 0.080 & 0.106 & 0.131 & 0.116 & \\
0.50 & 10 & 200 & 0.350 & 0.051 & 0.051 & 0.061 & 0.071 & 0.070 & \\
0.50 & 20 & 60 & 0.515 & 0.082 & 0.086 & 0.113 & 0.145 & 0.130 & \\
0.50 & 20 & 200 & 0.504 & 0.066 & 0.067 & 0.076 & 0.084 & 0.084 & \\
\bottomrule
\end{tabular}
\begin{tablenotes}\footnotesize
\item Note: PW estimation. Conv., conventional covariance estimator. Panel A: in the stable variant, homogeneous dependence with $\rho_x=0.20$ is maintained throughout; in the other variants, the pairwise innovation correlation increases from 0.20 to 0.50, or the innovation scale doubles, at the intervention. Rows with $\delta=0$ are null cells, in which coverage equals one minus the Type I error. Entries average over $k=1,2,3$ and two persistence patterns (6 cells per row). DK($2k$) and DK(NW), which followed the same qualitative pattern as DK($k$), are omitted for compactness. Panel B: $\rho_x$ is the average pairwise innovation correlation; entries average over $k=1,2,3$ and two persistence patterns (6 cells per row). The largest cell-level Monte Carlo standard error is approximately 0.021 for coverage and 0.022 for Type I error.
\end{tablenotes}
\end{threeparttable}
\end{table}

\begin{table}[p]
\centering
\begin{threeparttable}
\caption{Comparison of estimation approaches in the primary design}
\label{tab:res_est}
\footnotesize
\setlength{\tabcolsep}{3.5pt}
\begin{tabular}{llcccccccccc}
\toprule
\multicolumn{12}{l}{\textit{Panel A. Inferential calibration (null cells, $\delta=0$)}} \\
 & & \multicolumn{5}{c}{Type I error} & \multicolumn{5}{c}{SE/ESE} \\
\cmidrule(lr){3-7}\cmidrule(lr){8-12}
Pattern & $T$ & PW & CO & HAC$_0$ & HAC$_{\mathrm{NW}}$ & LS & PW & CO & HAC$_0$ & HAC$_{\mathrm{NW}}$ & LS \\
\midrule
Mild positive & 30 & 0.059 & 0.055 & 0.181 & 0.245 & 0.120 & 0.97 & 0.96 & 0.67 & 0.61 & 0.82 \\
 & 60 & 0.053 & 0.051 & 0.176 & 0.155 & 0.085 & 0.99 & 0.99 & 0.70 & 0.75 & 0.91 \\
 & 100 & 0.053 & 0.055 & 0.171 & 0.135 & 0.072 & 1.00 & 0.99 & 0.70 & 0.79 & 0.93 \\
 & 200 & 0.050 & 0.051 & 0.166 & 0.102 & 0.061 & 1.00 & 1.00 & 0.71 & 0.86 & 0.96 \\
Oscillatory & 30 & 0.052 & 0.054 & 0.011 & 0.085 & 0.078 & 0.99 & 0.99 & 1.46 & 0.91 & 0.93 \\
 & 60 & 0.048 & 0.046 & 0.006 & 0.060 & 0.060 & 1.01 & 1.02 & 1.50 & 1.00 & 0.97 \\
 & 100 & 0.048 & 0.048 & 0.006 & 0.054 & 0.061 & 1.01 & 1.02 & 1.51 & 1.01 & 0.97 \\
 & 200 & 0.052 & 0.048 & 0.004 & 0.040 & 0.051 & 1.01 & 1.01 & 1.52 & 1.07 & 0.99 \\
High persistence & 30 & 0.054 & 0.058 & 0.361 & 0.379 & 0.145 & 0.98 & 0.95 & 0.46 & 0.46 & 0.76 \\
 & 60 & 0.048 & 0.051 & 0.361 & 0.272 & 0.105 & 1.02 & 1.00 & 0.46 & 0.57 & 0.84 \\
 & 100 & 0.054 & 0.062 & 0.368 & 0.225 & 0.095 & 1.00 & 0.98 & 0.45 & 0.63 & 0.87 \\
 & 200 & 0.049 & 0.058 & 0.378 & 0.186 & 0.076 & 0.99 & 0.98 & 0.45 & 0.68 & 0.91 \\
\midrule
\multicolumn{12}{l}{\textit{Panel B. Bias of $\widehat\rho_1$ and RMSE of $\widehat\beta_3$ (all cells)}} \\
 & & \multicolumn{3}{c}{Bias of $\widehat\rho_1$} & \multicolumn{4}{c}{RMSE of $\widehat\beta_3$} & & & \\
\cmidrule(lr){3-5}\cmidrule(lr){6-9}
Pattern & $T$ & PW & CO & LS & PW & CO & HAC & LS & & & \\
\midrule
Mild positive & 30 & $-0.008$ & $-0.024$ & $-0.042$ & 0.0579 & 0.0699 & 0.0554 & 0.0513 & & & \\
 & 60 & $-0.005$ & $-0.012$ & $-0.021$ & 0.0214 & 0.0233 & 0.0202 & 0.0188 & & & \\
 & 100 & $-0.004$ & $-0.008$ & $-0.013$ & 0.0101 & 0.0106 & 0.0095 & 0.0088 & & & \\
 & 200 & $-0.002$ & $-0.004$ & $-0.007$ & 0.0036 & 0.0037 & 0.0034 & 0.0032 & & & \\
Oscillatory & 30 & $-0.030$ & $-0.014$ & 0.009 & 0.0245 & 0.0262 & 0.0301 & 0.0217 & & & \\
 & 60 & $-0.014$ & $-0.007$ & 0.004 & 0.0085 & 0.0087 & 0.0105 & 0.0075 & & & \\
 & 100 & $-0.009$ & $-0.004$ & 0.002 & 0.0039 & 0.0039 & 0.0048 & 0.0034 & & & \\
 & 200 & $-0.004$ & $-0.002$ & 0.001 & 0.0014 & 0.0014 & 0.0017 & 0.0012 & & & \\
High persistence & 30 & 0.005 & $-0.023$ & $-0.055$ & 0.0942 & 0.1346 & 0.0910 & 0.0844 & & & \\
 & 60 & 0.000 & $-0.013$ & $-0.029$ & 0.0381 & 0.0454 & 0.0362 & 0.0341 & & & \\
 & 100 & $-0.001$ & $-0.008$ & $-0.018$ & 0.0190 & 0.0210 & 0.0177 & 0.0169 & & & \\
 & 200 & $-0.001$ & $-0.004$ & $-0.009$ & 0.0070 & 0.0074 & 0.0065 & 0.0063 & & & \\
\midrule
\multicolumn{12}{l}{\textit{Panel C. Raw and size-adjusted power (homogeneous dependence, $\rho_x=0.20$)}} \\
 & & \multicolumn{4}{c}{Raw} & \multicolumn{4}{c}{Size-adjusted} & & \\
\cmidrule(lr){3-6}\cmidrule(lr){7-10}
$\delta$ & $T$ & PW & CO & HAC$_{\mathrm{NW}}$ & LS & PW & CO & HAC$_{\mathrm{NW}}$ & LS & & \\
\midrule
1.5 & 30 & 0.478 & 0.433 & 0.672 & 0.612 & 0.450 & 0.412 & 0.401 & 0.480 & & \\
 & 60 & 0.569 & 0.541 & 0.726 & 0.661 & 0.559 & 0.533 & 0.542 & 0.590 & & \\
 & 100 & 0.653 & 0.630 & 0.788 & 0.728 & 0.637 & 0.609 & 0.631 & 0.663 & & \\
 & 200 & 0.782 & 0.766 & 0.878 & 0.829 & 0.774 & 0.751 & 0.773 & 0.794 & & \\
2.0 & 30 & 0.586 & 0.520 & 0.788 & 0.718 & 0.561 & 0.502 & 0.520 & 0.584 & & \\
 & 60 & 0.684 & 0.648 & 0.837 & 0.777 & 0.674 & 0.639 & 0.659 & 0.709 & & \\
 & 100 & 0.767 & 0.745 & 0.885 & 0.837 & 0.752 & 0.723 & 0.749 & 0.779 & & \\
 & 200 & 0.882 & 0.867 & 0.951 & 0.922 & 0.874 & 0.851 & 0.876 & 0.895 & & \\
\bottomrule
\end{tabular}
\begin{tablenotes}\footnotesize
\item Note: PW and CO, \texttt{xtqregark} with PCSE; HAC$_0$ and HAC$_{\mathrm{NW}}$, quantile regression without an autoregressive-error model with DK(0) and DK(NW) standard errors (HAC denotes their common point estimator); LS, PW linear regression for the conditional mean with PCSE. All estimators are fitted at the true AR order and at the median. Panel A averages over 12 null cells per row ($k=1,2,3$; $N=10,20$; independent and homogeneous dependence). Panel B averages over all 36 cells per row. Panel C averages over 18 cells per row and uses the size-adjustment described in Table~\ref{tab:res_power}. The largest cell-level Monte Carlo standard error is approximately 0.022 for Type I error and 0.070 for size-adjusted power.
\end{tablenotes}
\end{threeparttable}
\end{table}

\begin{table}[p]
\centering
\begin{threeparttable}
\caption{Performance by innovation distribution and fitted quantile}
\label{tab:res_dist}
\footnotesize
\setlength{\tabcolsep}{3.5pt}
\begin{tabular}{lllccccccccccc}
\toprule
 & & & \multicolumn{4}{c}{Type I error} & \multicolumn{4}{c}{Coverage of $\beta_3$} & \multicolumn{3}{c}{Coverage of baseline} \\
\cmidrule(lr){4-7}\cmidrule(lr){8-11}\cmidrule(lr){12-14}
Distribution & $\tau$ & $T$ & PW & CO & HAC & LS & PW & CO & HAC & LS & PW & CO & HAC \\
\midrule
Normal & 0.25 & 60 & 0.064 & 0.064 & 0.244 & --- & 0.941 & 0.940 & 0.767 & --- & 0.943 & 0.926 & 0.760 \\
 &  & 200 & 0.054 & 0.053 & 0.143 & --- & 0.948 & 0.951 & 0.849 & --- & 0.945 & 0.946 & 0.828 \\
 & 0.50 & 60 & 0.059 & 0.058 & 0.225 & 0.098 & 0.947 & 0.941 & 0.791 & 0.901 & 0.956 & 0.947 & 0.776 \\
 &  & 200 & 0.042 & 0.045 & 0.133 & 0.061 & 0.957 & 0.952 & 0.863 & 0.941 & 0.948 & 0.944 & 0.851 \\
 & 0.75 & 60 & 0.070 & 0.070 & 0.218 & --- & 0.938 & 0.933 & 0.775 & --- & 0.947 & 0.946 & 0.770 \\
 &  & 200 & 0.047 & 0.052 & 0.132 & --- & 0.949 & 0.944 & 0.859 & --- & 0.942 & 0.939 & 0.845 \\
$t_3$ & 0.25 & 60 & 0.059 & 0.056 & 0.219 & --- & 0.942 & 0.936 & 0.776 & --- & 0.932 & 0.930 & 0.739 \\
 &  & 200 & 0.051 & 0.052 & 0.154 & --- & 0.948 & 0.947 & 0.851 & --- & 0.942 & 0.948 & 0.831 \\
 & 0.50 & 60 & 0.039 & 0.049 & 0.216 & 0.088 & 0.962 & 0.955 & 0.790 & 0.911 & 0.943 & 0.942 & 0.762 \\
 &  & 200 & 0.057 & 0.050 & 0.142 & 0.065 & 0.950 & 0.952 & 0.863 & 0.934 & 0.948 & 0.947 & 0.837 \\
 & 0.75 & 60 & 0.068 & 0.068 & 0.233 & --- & 0.936 & 0.934 & 0.768 & --- & 0.929 & 0.939 & 0.740 \\
 &  & 200 & 0.062 & 0.057 & 0.145 & --- & 0.940 & 0.941 & 0.857 & --- & 0.936 & 0.943 & 0.827 \\
$\chi^2_4$ & 0.25 & 60 & 0.052 & 0.048 & 0.206 & --- & 0.950 & 0.953 & 0.787 & --- & 0.956 & 0.954 & 0.759 \\
 &  & 200 & 0.055 & 0.051 & 0.145 & --- & 0.950 & 0.952 & 0.857 & --- & 0.949 & 0.946 & 0.846 \\
 & 0.50 & 60 & 0.066 & 0.053 & 0.216 & 0.097 & 0.939 & 0.937 & 0.774 & 0.902 & 0.953 & 0.946 & 0.745 \\
 &  & 200 & 0.049 & 0.050 & 0.142 & 0.057 & 0.949 & 0.948 & 0.868 & 0.940 & 0.948 & 0.941 & 0.845 \\
 & 0.75 & 60 & 0.063 & 0.079 & 0.230 & --- & 0.934 & 0.918 & 0.761 & --- & 0.926 & 0.922 & 0.711 \\
 &  & 200 & 0.053 & 0.049 & 0.143 & --- & 0.944 & 0.948 & 0.861 & --- & 0.933 & 0.932 & 0.824 \\
\bottomrule
\end{tabular}
\begin{tablenotes}\footnotesize
\item Note: PW and CO, \texttt{xtqregark} with PCSE; HAC, quantile regression without an autoregressive-error model with DK(NW) standard errors; LS, PW linear regression for the conditional mean with PCSE, evaluated at $\tau=0.50$ only. Homogeneous dependence ($\rho_x=0.20$), $N=10$, $k=1$. Type I error averages over two persistence patterns at $\delta=0$ (2 cells per row); coverage averages over two persistence patterns and $\delta=0,1.5$ (4 cells per row). Coverage of baseline refers to the baseline level of the fitted quantile. The largest cell-level Monte Carlo standard error for coverage is approximately 0.021.
\end{tablenotes}
\end{threeparttable}
\end{table}

\clearpage
\clearpage
\clearpage
\clearpage
\begin{table}[p]
\centering
\begin{threeparttable}
\caption{Estimated intervention effects on monthly PM$_{2.5}$ ($\mu$g/m$^3$), nine Bay Area counties, 2001--2022}
\label{tab:main}
\begin{tabular}{lcccc}
\toprule
 & \multicolumn{3}{c}{Quantile} & \\
\cmidrule(lr){2-4}
Parameter & $\tau=0.50$ & $\tau=0.75$ & $\tau=0.90$ & Mean \\
\midrule
Pre-intervention trend ($\beta_1$) & $-0.0074$ & $-0.0302$ & $-0.0374$ & $-0.0174$ \\
 & (0.0146) & (0.0147) & (0.0218) & (0.0155) \\
Level change, all months ($\beta_2$) & 0.0878 & 0.3070 & $-0.3659$ & 0.0655 \\
 & (0.7546) & (0.7694) & (1.1134) & (1.0921) \\
Trend change, all months ($\beta_3$) & 0.0027 & 0.0287 & 0.0476 & 0.0177 \\
 & (0.0150) & (0.0160) & (0.0252) & (0.0168) \\
Winter-specific level change ($\beta_4$) & $-3.0432$ & $-2.5930$ & $-2.8619$ & $-2.4310$ \\
 & (0.8979) & (1.0366) & (1.3477) & (0.9933) \\
\bottomrule
\end{tabular}
\begin{tablenotes}\footnotesize
\item Note: Quantile models were estimated with \texttt{xtqregark} and the mean model with \texttt{xtpraisk}; all models use Prais--Winsten estimation with AR(1) errors, county fixed effects, and month-of-year indicators. Panel-corrected standard errors are in parentheses. $N=9$ counties, $T=264$ months.
\end{tablenotes}
\end{threeparttable}
\end{table}

\clearpage
\begin{table}[p]
\centering
\begin{threeparttable}
\caption{Winter-specific level change ($\beta_4$) at the median under alternative estimators and standard errors}
\label{tab:se}
\begin{tabular}{llccc}
\toprule
Estimator & Standard error & $\widehat\beta_4$ & SE & $t$ \\
\midrule
Prais--Winsten AR(1) & Panel-corrected & $-3.0432$ & 0.8979 & $-3.39$ \\
Prais--Winsten AR(1) & Driscoll--Kraay, 1 lag & $-3.0432$ & 0.8644 & $-3.52$ \\
Prais--Winsten AR(1) & Conventional (independent) & $-3.0432$ & 0.2151 & $-14.15$ \\
Cochrane--Orcutt AR(1) & Panel-corrected & $-2.9721$ & 0.8840 & $-3.36$ \\
No AR model & Driscoll--Kraay, 2 lags & $-3.4754$ & 0.8692 & $-4.00$ \\
\bottomrule
\end{tabular}
\begin{tablenotes}\footnotesize
\item Note: All models include county fixed effects and month-of-year indicators.
\end{tablenotes}
\end{threeparttable}
\end{table}

\clearpage
\begin{table}[p]
\centering
\begin{threeparttable}
\caption{Sensitivity of the winter-specific level change ($\beta_4$) to wildfire-smoke months and to the seasonal specification}
\label{tab:sens}
\begin{tabular}{lccc}
\toprule
Specification & $\tau=0.50$ & $\tau=0.90$ & Mean \\
\midrule
Main model & $-3.0432$ & $-2.8619$ & $-2.4310$ \\
 & (0.8979) & (1.3477) & (0.9933) \\
Excluding wildfire-smoke months & $-2.9934$ & $-2.9601$ & $-2.7937$ \\
 & (0.8203) & (0.9425) & (0.7361) \\
\midrule
 & $\tau=0.50$ & $\tau=0.75$ & Mean \\
\midrule
Main model & $-3.0432$ & $-2.5930$ & $-2.4310$ \\
 & (0.8979) & (1.0366) & (0.9933) \\
Fourier seasonal terms (two harmonics) & $-1.3722$ & $-1.9099$ & $-1.3190$ \\
 & (0.8597) & (1.0392) & (0.8745) \\
\bottomrule
\end{tabular}
\begin{tablenotes}\footnotesize
\item Note: The wildfire-smoke months are October 2017, November 2018, and September 2020. The Fourier specification replaces the month-of-year indicators with $\sin(2\pi m/12)$, $\cos(2\pi m/12)$, $\sin(4\pi m/12)$, and $\cos(4\pi m/12)$. All models use Prais--Winsten estimation with AR(1) errors and county fixed effects; panel-corrected standard errors are in parentheses.
\end{tablenotes}
\end{threeparttable}
\end{table}

\clearpage

\clearpage
\begin{center}
{\Large\bfseries Supplement}
\end{center}
\addcontentsline{toc}{section}{Supplement}

\appendix
\setcounter{equation}{0}
\renewcommand{\theequation}{A.\arabic{equation}}

\section{Asymptotic theory}\label{app:theory}

This supplement develops large-$T$ theory for the estimators defined in Sections~\ref{sec:model} and \ref{sec:vce}. Throughout, $N$ and $k$ are fixed and $T\to\infty$; $C$ denotes a generic finite constant whose value may change between uses. The deterministic design and regression parameter may depend on $T$; this dependence is suppressed in the notation. For clarity, panels are balanced and observed without gaps at $t=1,\ldots,T$; Remark~\ref{rem:gaps} describes the extension to a fixed number of uninterrupted segments.

\subsection{The conditional (CO) estimator}\label{app:co}

\paragraph{Notation.} Write $\boldsymbol\theta=(\boldsymbol\beta',\boldsymbol\rho')'\in\mathbb{R}^{p}\times\mathcal{R}$, $\mathbf a=\boldsymbol\beta-\boldsymbol\beta_0$, $\mathbf b=\boldsymbol\rho-\boldsymbol\rho_0$, and $\mathbf U_{it}=(u_{i,t-1},\ldots,u_{i,t-k})'$. The CO criterion (\ref{eq:co}) is $S_T(\boldsymbol\theta)=\sum_{i=1}^N\sum_{t=k+1}^T c_\tau\{r_{it}(\boldsymbol\theta)\}$ with $r_{it}(\boldsymbol\theta)=\widetilde y_{it}(\boldsymbol\rho)-\widetilde{\mathbf x}_{it}(\boldsymbol\rho)'\boldsymbol\beta$, and $\widehat{\boldsymbol\theta}$ denotes any global minimizer of $S_T$ over $\mathbb{R}^p\times\mathcal{R}$. Substituting $y_{it}=\mathbf x_{it}'\boldsymbol\beta_0+u_{it}$ gives the exact identity
\begin{equation}\label{eq:A_resid}
r_{it}(\boldsymbol\theta)=\varepsilon_{it}-m_{it}(\boldsymbol\theta),\qquad
m_{it}(\boldsymbol\theta)=\widetilde{\mathbf x}_{it}(\boldsymbol\rho)'\mathbf a+\mathbf U_{it}'\mathbf b,
\end{equation}
where $\widetilde{\mathbf x}_{it}(\boldsymbol\rho)=\widetilde{\mathbf x}_{it}(\boldsymbol\rho_0)-\sum_{j}b_j\mathbf x_{i,t-j}$. The residual therefore depends on $\boldsymbol\theta$ only through $m_{it}(\boldsymbol\theta)$, which is $\mathcal F_{t-1}$-measurable and bilinear in $(\mathbf a,\mathbf b)$.

Let $a_l=1$ for coefficients of regressors that grow linearly in $t$ (trend and trend-change terms) and $a_l=0$ otherwise, $\mathbf D_\beta=\operatorname{diag}(T^{1/2+a_l})$, and $\mathbf D_T=\operatorname{diag}(\mathbf D_\beta,T^{1/2}\mathbf I_k)$, as in Section~\ref{sec:asymp}. Define the normalized regressors $\bar{\mathbf X}_{it,j}=T^{1/2}\mathbf D_\beta^{-1}\mathbf x_{i,t-j}$ for $j=0,\ldots,k$, so that $\boldsymbol\xi_{it}(\boldsymbol\rho)=T^{1/2}\mathbf D_\beta^{-1}\widetilde{\mathbf x}_{it}(\boldsymbol\rho)=\bar{\mathbf X}_{it,0}-\sum_j\rho_j\bar{\mathbf X}_{it,j}$, and let $\mathbf G_{it}(\boldsymbol\rho)=(\boldsymbol\xi_{it}(\boldsymbol\rho)',\mathbf U_{it}')'$. In local coordinates $\boldsymbol\delta=\mathbf D_T(\boldsymbol\theta-\boldsymbol\theta_0)$,
\begin{equation}\label{eq:A_local}
m_{it}(\boldsymbol\theta)=T^{-1/2}\mathbf G_{it}(\boldsymbol\rho)'\boldsymbol\delta,
\qquad T^{-1/2}\mathbf G_{it}(\boldsymbol\rho_0)=\mathbf D_T^{-1}\mathbf g_{it},
\end{equation}
with $\mathbf g_{it}$ as in Section~\ref{sec:vce} evaluated at $\boldsymbol\theta_0$. Let $\psi_{it}=\tau-I(\varepsilon_{it}<0)$, $\mathbf h_t=\sum_i\psi_{it}\mathbf g_{it}$, and $\mathbf W_T=\mathbf D_T^{-1}\sum_t\mathbf h_t=T^{-1/2}\sum_{i,t}\psi_{it}\mathbf G_{it}(\boldsymbol\rho_0)$.

\paragraph{Assumptions.}
\begin{itemize}
\item[A1] (Model.) Model (\ref{eq:model}) holds with $\boldsymbol\rho_0$ in the interior of a compact set $\mathcal R$ contained in the stationarity region, and $u_{it}$ is the causal stationary solution. With $\mathcal F_t=\sigma\{\boldsymbol\varepsilon_s:s\le t\}$, $\boldsymbol\varepsilon_t=(\varepsilon_{1t},\ldots,\varepsilon_{Nt})'$, the innovations satisfy $P(\varepsilon_{it}\le 0\mid\mathcal F_{t-1})=\tau$ almost surely, after the constant $\tau$th conditional quantile has been absorbed into the intercept (Remark~\ref{rem:intercept}).
\item[A2] (Dependence and moments.) The process $\{(\boldsymbol\varepsilon_t',\mathbf u_t')'\}$ is strictly stationary and $\alpha$-mixing with coefficients satisfying $\sum_{m\ge1}\alpha(m)^{\eta/(2+\eta)}<\infty$ for some $\eta>0$, and $E|u_{it}|^{4+2\eta}<\infty$. Contemporaneous dependence among $\varepsilon_{1t},\ldots,\varepsilon_{Nt}$ is unrestricted.
\item[A3] (Conditional density.) Conditional on $\mathcal F_{t-1}$, $\varepsilon_{it}$ has a density $f_{it}(\cdot\mid\mathcal F_{t-1})$ such that, almost surely, (i) $f_{it}(s\mid\mathcal F_{t-1})\le\bar f$; (ii) $|f_{it}(s\mid\mathcal F_{t-1})-f_{it}(0\mid\mathcal F_{t-1})|\le L|s|$; and (iii) $f_{it}(s\mid\mathcal F_{t-1})\ge\underline f>0$ for $|s|\le c_0$.
\item[A4] (Design.) The regressors are nonrandom and (i) $\sup_{i,t,T}T^{-a_l}|x_{it,l}|<\infty$; (ii) for each $i$ and $j,j'\in\{0,\ldots,k\}$, the limits of $T^{-1}\sum_t\bar{\mathbf X}_{it,j}\bar{\mathbf X}_{it,j'}'$ and $T^{-1}\sum_t\bar{\mathbf X}_{it,j}$ exist; (iii) the normalized transformed design is uniformly nondegenerate:
\[
\liminf_{T\to\infty}\ \inf_{\boldsymbol\rho\in\mathcal R}\ \lambda_{\min}\Big\{T^{-1}\sum_{i,t}\boldsymbol\xi_{it}(\boldsymbol\rho)\boldsymbol\xi_{it}(\boldsymbol\rho)'\Big\}>0.
\]
\item[A5] (Limits.) (i) For $j,j'\in\{0,\ldots,k\}$, the averages $T^{-1}\sum_tf_{it}(0\mid\mathcal F_{t-1})\bar{\mathbf X}_{it,j}\bar{\mathbf X}_{it,j'}'$, $T^{-1}\sum_tf_{it}(0\mid\mathcal F_{t-1})\bar{\mathbf X}_{it,j}\mathbf U_{it}'$, and $T^{-1}\sum_tf_{it}(0\mid\mathcal F_{t-1})\mathbf U_{it}\mathbf U_{it}'$ converge in probability to nonrandom limits, so that $T^{-1}\sum_{i,t}f_{it}(0\mid\mathcal F_{t-1})\mathbf G_{it}(\boldsymbol\rho)\mathbf G_{it}(\boldsymbol\rho)'\xrightarrow{p}\mathbf H(\boldsymbol\rho)$ for each $\boldsymbol\rho\in\mathcal R$, with $\mathbf H=\mathbf H(\boldsymbol\rho_0)$ positive definite. (ii) $T^{-1}\sum_tE\{(\sum_i\psi_{it}\mathbf G_{it}(\boldsymbol\rho_0))(\sum_i\psi_{it}\mathbf G_{it}(\boldsymbol\rho_0))'\mid\mathcal F_{t-1}\}\xrightarrow{p}\mathbf M$, positive definite.
\end{itemize}

These conditions formalize those stated in Section~\ref{sec:asymp}. For stationary simulation designs with temporally independent innovations, the conditional innovation densities and contemporaneous score covariances are nonrandom. Verification of A1--A5 additionally requires the stated moment, density, design, and nondegeneracy conditions. The $t_3$ and time-varying dependence or scale designs assess performance beyond the assumptions imposed here. No compactness is imposed on the regression coefficients.

\paragraph{Auxiliary results.} The following weighted law of large numbers is used repeatedly: if $\{Z_t\}$ is strictly stationary and $\alpha$-mixing as in A2 with $E|Z_t|^{1+\eta'}<\infty$ for some $\eta'>0$, and $c_{Tt}$ are nonrandom with $\sup_{t,T}|c_{Tt}|<\infty$, then $T^{-1}\sum_tc_{Tt}(Z_t-EZ_t)\xrightarrow{p}0$. This follows from the $L_1$-mixingale law of large numbers of \citet{S-andrews1988}. The identity of \citet{S-knight1998},
\begin{equation}\label{eq:A_knight}
c_\tau(\varepsilon-v)-c_\tau(\varepsilon)=-v\{\tau-I(\varepsilon<0)\}+\int_0^v\{I(\varepsilon\le s)-I(\varepsilon\le0)\}\,ds,
\end{equation}
is used to expand the criterion.

\begin{lemma}\label{lem:A_expand}
For $\boldsymbol\rho\in\mathcal R$ and $\boldsymbol\delta\in\mathbb R^{p+k}$, let $Z_T(\boldsymbol\delta;\boldsymbol\rho)=\sum_{i,t}[c_\tau\{\varepsilon_{it}-T^{-1/2}\mathbf G_{it}(\boldsymbol\rho)'\boldsymbol\delta\}-c_\tau(\varepsilon_{it})]$ and $\mathbf W_T(\boldsymbol\rho)=T^{-1/2}\sum_{i,t}\psi_{it}\mathbf G_{it}(\boldsymbol\rho)$. Under A1--A5, for every $K<\infty$,
\[
\sup_{|\boldsymbol\delta|\le K,\ \boldsymbol\rho\in\mathcal R}\left|Z_T(\boldsymbol\delta;\boldsymbol\rho)+\boldsymbol\delta'\mathbf W_T(\boldsymbol\rho)-\tfrac12\boldsymbol\delta'\mathbf H(\boldsymbol\rho)\boldsymbol\delta\right|\xrightarrow{p}0,
\]
and $\sup_{\boldsymbol\rho\in\mathcal R}|\mathbf W_T(\boldsymbol\rho)-\mathbf W_T|/|\boldsymbol\rho-\boldsymbol\rho_0|=O_p(1)$.
\end{lemma}

\begin{proof}
\emph{Pointwise expansion.} Fix $\boldsymbol\rho$ and $\boldsymbol\delta$ with $|\boldsymbol\delta|\le K$, and let $v_{it}=T^{-1/2}\mathbf G_{it}(\boldsymbol\rho)'\boldsymbol\delta$, which is $\mathcal F_{t-1}$-measurable. Because $\mathcal R$ is compact and the $\bar{\mathbf X}_{it,j}$ are bounded (A4(i)), $|\mathbf G_{it}(\boldsymbol\rho)|\le C(1+|\mathbf U_{it}|)$ uniformly in $\boldsymbol\rho\in\mathcal R$, so $|v_{it}|\le CKT^{-1/2}(1+|\mathbf U_{it}|)$. By (\ref{eq:A_knight}), $Z_T(\boldsymbol\delta;\boldsymbol\rho)=-\boldsymbol\delta'\mathbf W_T(\boldsymbol\rho)+\sum_{i,t}R_{it}$, where $R_{it}=\int_0^{v_{it}}\{I(\varepsilon_{it}\le s)-I(\varepsilon_{it}\le0)\}ds\ge0$. By A3(ii),
\[
E(R_{it}\mid\mathcal F_{t-1})=\int_0^{v_{it}}\{F_{it}(s\mid\mathcal F_{t-1})-F_{it}(0\mid\mathcal F_{t-1})\}ds=\tfrac12f_{it}(0\mid\mathcal F_{t-1})v_{it}^2+e_{it},\qquad|e_{it}|\le L|v_{it}|^3.
\]
By A2 and fixed $N$ and $k$, $\sup_{i,t}E(1+|\mathbf U_{it}|)^3<\infty$. Consequently, uniformly over $|\boldsymbol\delta|\le K$ and $\boldsymbol\rho\in\mathcal R$,
\[
\sum_{i,t}E|v_{it}|^3\le CK^3T^{-3/2}\sum_{i,t}E(1+|\mathbf U_{it}|)^3=O(T^{-1/2}).
\]
Markov's inequality therefore also gives $\sum_{i,t}|v_{it}|^3=O_p(T^{-1/2})$. Hence $\sum_{i,t}E(R_{it}\mid\mathcal F_{t-1})=\frac12\boldsymbol\delta'\{T^{-1}\sum_{i,t}f_{it}(0\mid\mathcal F_{t-1})\mathbf G_{it}(\boldsymbol\rho)\mathbf G_{it}(\boldsymbol\rho)'\}\boldsymbol\delta+O_p(T^{-1/2})$, which converges in probability to $\frac12\boldsymbol\delta'\mathbf H(\boldsymbol\rho)\boldsymbol\delta$ by A5(i). Since $R_{it}\le|v_{it}|I(|\varepsilon_{it}|\le|v_{it}|)$, $\sum_{i,t}E(R_{it}^2)\le2\bar f\sum_{i,t}E|v_{it}|^3=O(T^{-1/2})$. The time-aggregated centered remainders $A_{Tt}=\sum_i\{R_{it}-E(R_{it}\mid\mathcal F_{t-1})\}$ form a martingale difference array. Since $N$ is fixed,
\[
\sum_tE(A_{Tt}^2)\le N\sum_{i,t}E(R_{it}^2)=O(T^{-1/2}),
\]
so $\sum_tA_{Tt}=o_p(1)$. Thus $Z_T(\boldsymbol\delta;\boldsymbol\rho)+\boldsymbol\delta'\mathbf W_T(\boldsymbol\rho)-\frac12\boldsymbol\delta'\mathbf H(\boldsymbol\rho)\boldsymbol\delta\xrightarrow{p}0$ for each $(\boldsymbol\delta,\boldsymbol\rho)$.

\emph{Uniformity in $\boldsymbol\delta$.} For fixed $\boldsymbol\rho$, $F_T(\boldsymbol\delta;\boldsymbol\rho)=Z_T(\boldsymbol\delta;\boldsymbol\rho)+\boldsymbol\delta'\mathbf W_T(\boldsymbol\rho)$ is convex in $\boldsymbol\delta$, as the sum of a convex and a linear function, and the preceding calculation shows that it converges pointwise in probability to $\frac12\boldsymbol\delta'\mathbf H(\boldsymbol\rho)\boldsymbol\delta$. The convexity lemma \citep{S-pollard1991,S-hjortpollard1993} then gives uniform convergence on compact $\boldsymbol\delta$-sets. The vector $\mathbf W_T(\boldsymbol\rho)$ itself need not converge.

\emph{Uniformity in $\boldsymbol\rho$.} For $\boldsymbol\rho,\boldsymbol\rho'\in\mathcal R$, write $v_{it}=T^{-1/2}\mathbf G_{it}(\boldsymbol\rho')'\boldsymbol\delta$ and $w_{it}=-T^{-1/2}\sum_j(\rho_j-\rho'_j)\bar{\mathbf X}_{it,j}'\boldsymbol\delta_\beta$, so that $T^{-1/2}\mathbf G_{it}(\boldsymbol\rho)'\boldsymbol\delta=v_{it}+w_{it}$. The term $w_{it}$ is nonrandom with $|w_{it}|\le CT^{-1/2}|\boldsymbol\rho-\boldsymbol\rho'|K$. Applying (\ref{eq:A_knight}) around $\varepsilon_{it}-v_{it}$ and writing $\tau-I(\varepsilon_{it}<v_{it})=\psi_{it}+\{I(\varepsilon_{it}<0)-I(\varepsilon_{it}<v_{it})\}$,
\[
|Z_T(\boldsymbol\delta;\boldsymbol\rho)-Z_T(\boldsymbol\delta;\boldsymbol\rho')|\le\Big|\sum_{i,t}w_{it}\psi_{it}\Big|+2\sum_{i,t}|w_{it}|J_{it},\qquad J_{it}=I\{|\varepsilon_{it}|\le CKT^{-1/2}(1+|\mathbf U_{it}|)\},
\]
where $J_{it}$ dominates both $I(|\varepsilon_{it}|\le|v_{it}|)$ and $I(|\varepsilon_{it}-v_{it}|\le|w_{it}|)$ for all $|\boldsymbol\delta|\le K$ and $\boldsymbol\rho,\boldsymbol\rho'\in\mathcal R$. The first term is bounded by $|\boldsymbol\rho-\boldsymbol\rho'|K\sum_j|T^{-1/2}\sum_{i,t}\psi_{it}\bar{\mathbf X}_{it,j}|=|\boldsymbol\rho-\boldsymbol\rho'|K\,O_p(1)$, because each inner sum is a martingale with bounded nonrandom weights. By A3(i), $E\sum_{i,t}J_{it}\le2\bar fCKT^{-1/2}\sum_{i,t}E(1+|\mathbf U_{it}|)=O(KT^{1/2})$, so the second term is $|\boldsymbol\rho-\boldsymbol\rho'|K^2O_p(1)$. The same bilinear argument gives $\mathbf W_T(\boldsymbol\rho)-\mathbf W_T(\boldsymbol\rho')=-\sum_j(\rho_j-\rho'_j)T^{-1/2}\sum_{i,t}\psi_{it}(\bar{\mathbf X}_{it,j}',\mathbf 0')'=|\boldsymbol\rho-\boldsymbol\rho'|O_p(1)$, and $\mathbf H(\boldsymbol\rho)$ is a quadratic polynomial in $\boldsymbol\rho$. Combining the pointwise result on a finite grid of mesh $\gamma$ over $\mathcal R$ with these moduli, the supremum in the lemma is bounded by $o_p(1)+\gamma K(1+K)O_p(1)$; letting $\gamma\to0$ completes the proof.
\end{proof}

\begin{lemma}\label{lem:A_consistency}
Under A1--A5, $\widehat{\boldsymbol\rho}\xrightarrow{p}\boldsymbol\rho_0$ and $T^{-1/2}|\mathbf D_\beta(\widehat{\boldsymbol\beta}-\boldsymbol\beta_0)|\xrightarrow{p}0$.
\end{lemma}

\begin{proof}
Let $\boldsymbol\alpha=T^{-1/2}\mathbf D_\beta\mathbf a$, so that $\widetilde{\mathbf x}_{it}(\boldsymbol\rho)'\mathbf a=\boldsymbol\xi_{it}(\boldsymbol\rho)'\boldsymbol\alpha$, and define
\[
G_T(\boldsymbol\alpha,\boldsymbol\rho)=T^{-1}\{S_T(\boldsymbol\theta)-S_T(\boldsymbol\theta_0)\}=T^{-1}\sum_{i,t}[c_\tau\{\varepsilon_{it}-\boldsymbol\xi_{it}(\boldsymbol\rho)'\boldsymbol\alpha-\mathbf U_{it}'\mathbf b\}-c_\tau(\varepsilon_{it})].
\]
For an $\mathcal F_{t-1}$-measurable $m$, (\ref{eq:A_knight}) and A1 give $E\{c_\tau(\varepsilon_{it}-m)-c_\tau(\varepsilon_{it})\mid\mathcal F_{t-1}\}=\ell_{it}(m)=\int_0^m\{F_{it}(s\mid\mathcal F_{t-1})-\tau\}ds$. By A3, $\ell_{it}(m)\ge\ell_0(|m|)$, where $\ell_0(v)=\underline f\{\min(v,c_0)^2/2+c_0(v-c_0)_+\}$ is convex, nondecreasing, and positive for $v>0$; moreover $|c_\tau(\varepsilon-m)-c_\tau(\varepsilon)|\le|m|$. Let $\bar G_T(\boldsymbol\alpha,\boldsymbol\rho)=E\{G_T(\boldsymbol\alpha,\boldsymbol\rho)\}$.

\emph{Step 1 (uniform approximation on compacts).} Fix $A<\infty$. The summands of $G_T$ have the form $\phi_i(\mathbf z_{it},d_{it})$, where $\mathbf z_{it}=(\varepsilon_{it},\mathbf U_{it}')'$, $d_{it}=\boldsymbol\xi_{it}(\boldsymbol\rho)'\boldsymbol\alpha$ is nonrandom with $|d_{it}|\le CA$, and $\phi_i(\mathbf z,d)=c_\tau(\varepsilon-d-\mathbf U'\mathbf b)-c_\tau(\varepsilon)$ satisfies $|\phi_i(\mathbf z,d)-\phi_i(\mathbf z,d')|\le|d-d'|$ and $|\phi_i(\mathbf z,d)|\le CA+C|\mathbf U|$. Because the deterministic input enters inside a nonlinear function, the weighted law of large numbers does not apply directly, so the following reduction is used. For fixed $(\boldsymbol\alpha,\boldsymbol\rho)$ and $\gamma>0$, let $d^{(1)},\ldots,d^{(m_\gamma)}$ be a $\gamma$-grid of $[-CA,CA]$ and let $m(i,t)$ index the grid point nearest $d_{it}$. Then
\[
\Big|G_T-\bar G_T-\sum_{m=1}^{m_\gamma}T^{-1}\sum_{i,t}I\{m(i,t)=m\}\big[\phi_i(\mathbf z_{it},d^{(m)})-E\phi_i(\mathbf z_{it},d^{(m)})\big]\Big|\le2\gamma\,\frac{N(T-k)}{T}.
\]
For each of the finitely many grid points, $\phi_i(\mathbf z_{it},d^{(m)})$ is a fixed measurable function of the strictly stationary, $\alpha$-mixing process in A2, with a moment of order greater than one, and the indicators $I\{m(i,t)=m\}$ are bounded nonrandom weights. The weighted law of large numbers therefore applies to each inner sum, so $G_T-\bar G_T=O_p(\gamma)+o_p(1)$, and letting $\gamma\to0$ gives $G_T(\boldsymbol\alpha,\boldsymbol\rho)-\bar G_T(\boldsymbol\alpha,\boldsymbol\rho)\xrightarrow{p}0$ for each $(\boldsymbol\alpha,\boldsymbol\rho)$. For uniformity, the modulus
\[
|G_T(\boldsymbol\alpha,\boldsymbol\rho)-G_T(\boldsymbol\alpha',\boldsymbol\rho')|\le C|\boldsymbol\alpha-\boldsymbol\alpha'|+|\boldsymbol\rho-\boldsymbol\rho'|\Big(CA+T^{-1}\sum_{i,t}|\mathbf U_{it}|\Big),
\]
valid for $|\boldsymbol\alpha|,|\boldsymbol\alpha'|\le A$ and $\boldsymbol\rho,\boldsymbol\rho'\in\mathcal R$, holds with the analogous nonrandom bound for $\bar G_T$. Since $T^{-1}\sum_{i,t}|\mathbf U_{it}|=O_p(1)$, pointwise convergence on a finite net of $\{|\boldsymbol\alpha|\le A\}\times\mathcal R$ extends to
\[
\sup_{|\boldsymbol\alpha|\le A,\ \boldsymbol\rho\in\mathcal R}|G_T(\boldsymbol\alpha,\boldsymbol\rho)-\bar G_T(\boldsymbol\alpha,\boldsymbol\rho)|\xrightarrow{p}0.
\]
In addition, $G_T(\cdot,\boldsymbol\rho)$ is convex for each $\boldsymbol\rho$, which is used in Step 2.

\emph{Step 2 (minimizers are bounded).} Because the $\boldsymbol\xi_{it}(\boldsymbol\rho)$ are bounded, A4(iii) implies that, for some $c_\xi>0$, all $\boldsymbol\rho\in\mathcal R$, and all large $T$,
\[
T^{-1}\sum_{i,t}|\boldsymbol\xi_{it}(\boldsymbol\rho)'\boldsymbol\alpha|\ge c_\xi|\boldsymbol\alpha|.
\] Since $\ell_0(v)\ge\underline fc_0(v-c_0)$ and $|\boldsymbol\xi'\boldsymbol\alpha+\mathbf U'\mathbf b|\ge|\boldsymbol\xi'\boldsymbol\alpha|-|\mathbf U||\mathbf b|$, $\bar G_T(\boldsymbol\alpha,\boldsymbol\rho)\ge\underline fc_0(c_\xi|\boldsymbol\alpha|-C)$, whereas $\bar G_T(\mathbf 0,\boldsymbol\rho)\le C$. Choose $A$ such that $\inf_{|\boldsymbol\alpha|=A,\boldsymbol\rho}\bar G_T(\boldsymbol\alpha,\boldsymbol\rho)\ge\sup_{\boldsymbol\rho}\bar G_T(\mathbf 0,\boldsymbol\rho)+1$. By Step 1, with probability approaching one,
\[
\inf_{|\boldsymbol\alpha|=A,\ \boldsymbol\rho\in\mathcal R}\{G_T(\boldsymbol\alpha,\boldsymbol\rho)-G_T(\mathbf 0,\boldsymbol\rho)\}\ge\tfrac12.
\]
Convexity then implies the same lower bound for $|\boldsymbol\alpha|\ge A$. Hence $\inf_{\boldsymbol\alpha}G_T(\boldsymbol\alpha,\boldsymbol\rho)=\inf_{|\boldsymbol\alpha|\le A}G_T(\boldsymbol\alpha,\boldsymbol\rho)$ for all $\boldsymbol\rho$, and $|\widehat{\boldsymbol\alpha}|\le A$.

\emph{Step 3 (identification of $\boldsymbol\rho$).} Fix $\eta>0$. For $|\mathbf b|\ge\eta$ and any $\boldsymbol\alpha$, the terms $d_{it}=\boldsymbol\xi_{it}(\boldsymbol\rho)'\boldsymbol\alpha$ are nonrandom, so
\[
\bar G_T(\boldsymbol\alpha,\boldsymbol\rho)\ge\frac{T-k}{T}\,\kappa(\eta),\qquad
\kappa(\eta)=\inf_{|\mathbf b|\ge\eta,\ \boldsymbol\rho_0+\mathbf b\in\mathcal R,\ d\in\mathbb R}E\,\ell_0(|\mathbf U_{1t}'\mathbf b+d|).
\]
The function $(\mathbf b,d)\mapsto E\ell_0(|\mathbf U_{1t}'\mathbf b+d|)$ is continuous, diverges as $|d|\to\infty$ uniformly in $\mathbf b$, and is positive because $\mathbf U_{1t}'\mathbf b$ is not almost surely constant. To see this without imposing serial independence or a mean restriction on the innovations, let $j^\ast$ be the most recent lag with $b_{j^\ast}\ne0$. Conditional on $\mathcal F_{t-j^\ast-1}$, the older lags $u_{1,t-j}$, $j>j^\ast$, are measurable, and $u_{1,t-j^\ast}=\sum_l\rho_{0l}u_{1,t-j^\ast-l}+\varepsilon_{1,t-j^\ast}$, where $\varepsilon_{1,t-j^\ast}$ has a conditional density by A3. Hence $\mathbf U_{1t}'\mathbf b+d$ equals $b_{j^\ast}\varepsilon_{1,t-j^\ast}$ plus an $\mathcal F_{t-j^\ast-1}$-measurable term, has a continuous conditional distribution, and is nonzero with probability one, so $E\ell_0(|\mathbf U_{1t}'\mathbf b+d|)>0$ for every $\mathbf b\ne\mathbf 0$ and every $d$. Hence $\kappa(\eta)>0$. By Steps 1 and 2, $\inf_{\boldsymbol\alpha}G_T(\boldsymbol\alpha,\boldsymbol\rho)\ge\kappa(\eta)-o_p(1)$ uniformly over $|\boldsymbol\rho-\boldsymbol\rho_0|\ge\eta$, whereas $\inf_{\boldsymbol\alpha}G_T(\boldsymbol\alpha,\boldsymbol\rho_0)\le G_T(\mathbf 0,\boldsymbol\rho_0)=0$. Since $\widehat{\boldsymbol\rho}$ minimizes $\inf_{\boldsymbol\alpha}G_T(\boldsymbol\alpha,\cdot)$, $P(|\widehat{\boldsymbol\rho}-\boldsymbol\rho_0|\ge\eta)\to0$.

\emph{Step 4 (normalized consistency of $\widehat{\boldsymbol\beta}$).} Fix $\eta'>0$. For $|\boldsymbol\alpha|\ge\eta'$ and $|\mathbf b|\le\eta$, two applications of Jensen's inequality to the convex nondecreasing function $x\mapsto\ell_0(x_+)$ give $\bar G_T(\boldsymbol\alpha,\boldsymbol\rho)\ge\ell_0\{(c_\xi'\eta'-\eta E|\mathbf U_{1t}|)_+\}$, which is positive when $\eta$ is small relative to $\eta'$; here $c_\xi'>0$ is the per-observation analog of $c_\xi$. Since $G_T(\widehat{\boldsymbol\alpha},\widehat{\boldsymbol\rho})\le G_T(\mathbf 0,\widehat{\boldsymbol\rho})\le|\widehat{\mathbf b}|\,T^{-1}\sum_{i,t}|\mathbf U_{it}|\xrightarrow{p}0$, Steps 1--3 imply $P(|\widehat{\boldsymbol\alpha}|\ge\eta')\to0$.
\end{proof}

\begin{theorem}\label{thm:co}
Under A1--A5, the CO estimator satisfies
\[
\mathbf D_T(\widehat{\boldsymbol\theta}-\boldsymbol\theta_0)=\mathbf H^{-1}\mathbf W_T+o_p(1)\xrightarrow{d}N(\mathbf 0,\mathbf H^{-1}\mathbf M\mathbf H^{-1}).
\]
\end{theorem}

\begin{proof}
Let $\widehat{\boldsymbol\delta}=\mathbf D_T(\widehat{\boldsymbol\theta}-\boldsymbol\theta_0)$. By (\ref{eq:A_resid})--(\ref{eq:A_local}), $S_T(\boldsymbol\theta_0+\mathbf D_T^{-1}\boldsymbol\delta)-S_T(\boldsymbol\theta_0)=Z_T(\boldsymbol\delta;\boldsymbol\rho_0+T^{-1/2}\boldsymbol\delta_\rho)$. The criterion is not jointly convex in $\boldsymbol\delta$, because $\boldsymbol\rho$ enters the design. For a fixed index $\boldsymbol\rho$, however, $Z_T(\cdot;\boldsymbol\rho)$ is convex with $Z_T(\mathbf 0;\boldsymbol\rho)=0$.

\emph{Tightness.} Because $\mathbf H(\boldsymbol\rho)$ is continuous and $\mathbf H(\boldsymbol\rho_0)=\mathbf H$ is positive definite, there are $\eta>0$ and $\lambda>0$ such that $\lambda_{\min}\{\mathbf H(\boldsymbol\rho)\}\ge\lambda$ for $|\boldsymbol\rho-\boldsymbol\rho_0|\le\eta$. By Lemma~\ref{lem:A_expand}, $\sup_{|\boldsymbol\rho-\boldsymbol\rho_0|\le\eta}|\mathbf W_T(\boldsymbol\rho)|=O_p(1)$, and on $|\boldsymbol\delta|=K$, $|\boldsymbol\rho-\boldsymbol\rho_0|\le\eta$, $Z_T(\boldsymbol\delta;\boldsymbol\rho)\ge\lambda K^2/2-K\sup_{\boldsymbol\rho}|\mathbf W_T(\boldsymbol\rho)|-o_p(1)$. Bounding the linear term and the uniform remainder against the quadratic term, for every $\epsilon>0$, $K$ can be chosen sufficiently large that, with probability at least $1-\epsilon$ for all sufficiently large $T$,
\[
\inf_{|\boldsymbol\delta|=K,\ |\boldsymbol\rho-\boldsymbol\rho_0|\le\eta}Z_T(\boldsymbol\delta;\boldsymbol\rho)\ge\frac{\lambda K^2}{4}.
\] Convexity then gives $Z_T(\boldsymbol\delta;\boldsymbol\rho)\ge(|\boldsymbol\delta|/K)Z_T(K\boldsymbol\delta/|\boldsymbol\delta|;\boldsymbol\rho)>0$ for $|\boldsymbol\delta|\ge K$. Because $Z_T(\widehat{\boldsymbol\delta};\widehat{\boldsymbol\rho})=S_T(\widehat{\boldsymbol\theta})-S_T(\boldsymbol\theta_0)\le0$ and $|\widehat{\boldsymbol\rho}-\boldsymbol\rho_0|\le\eta$ with probability approaching one (Lemma~\ref{lem:A_consistency}), $|\widehat{\boldsymbol\delta}|<K$ with probability at least $1-2\epsilon$ for large $T$. Hence $\widehat{\boldsymbol\delta}=O_p(1)$.

\emph{Limit.} For $|\boldsymbol\delta|\le K$, the index $\boldsymbol\rho_0+T^{-1/2}\boldsymbol\delta_\rho$ lies within $KT^{-1/2}$ of $\boldsymbol\rho_0$. Lemma~\ref{lem:A_expand}, together with the Lipschitz continuity of $\mathbf W_T(\cdot)$ and $\mathbf H(\cdot)$, gives
\[
\sup_{|\boldsymbol\delta|\le K}\left|S_T(\boldsymbol\theta_0+\mathbf D_T^{-1}\boldsymbol\delta)-S_T(\boldsymbol\theta_0)+\boldsymbol\delta'\mathbf W_T-\tfrac12\boldsymbol\delta'\mathbf H\boldsymbol\delta\right|\xrightarrow{p}0.
\]
The quadratic approximation has the unique minimizer $\mathbf H^{-1}\mathbf W_T=O_p(1)$, and outside an $\epsilon$-ball around it exceeds its minimum by at least $\lambda\epsilon^2/2$. Because $\widehat{\boldsymbol\delta}$ minimizes the criterion and is tight, $\widehat{\boldsymbol\delta}-\mathbf H^{-1}\mathbf W_T\xrightarrow{p}0$.

\emph{Distribution.} Under A1, $E(\psi_{it}\mid\mathcal F_{t-1})=0$, and $\mathbf G_{it}(\boldsymbol\rho_0)$ is $\mathcal F_{t-1}$-measurable, so the terms $T^{-1/2}\sum_i\psi_{it}\mathbf G_{it}(\boldsymbol\rho_0)$, $t=k+1,\ldots,T$, form a martingale difference array. Its conditional variance converges to $\mathbf M$ by A5(ii). The conditional Lindeberg condition holds because $|\psi_{it}|\le1$, $|\mathbf G_{it}(\boldsymbol\rho_0)|\le C(1+|\mathbf U_{it}|)$, and $E|\mathbf U_{it}|^{2+\eta}<\infty$. The martingale central limit theorem \citep[][Corollary 3.1]{S-hallheyde1980} gives $\mathbf W_T\xrightarrow{d}N(\mathbf 0,\mathbf M)$, and the result follows.
\end{proof}

\begin{remark}[Block structure]\label{rem:block}
If $f_{it}(0\mid\mathcal F_{t-1})$ and $E(\psi_{it}\psi_{jt}\mid\mathcal F_{t-1})$ are nonrandom constants and the quantile-centered stationary errors satisfy $E(\mathbf U_{it})=\mathbf 0$, the off-diagonal blocks of $\mathbf H$ and $\mathbf M$ vanish. Both matrices are then block diagonal between $\boldsymbol\beta$ and $\boldsymbol\rho$, and the first-order distribution of $\widehat{\boldsymbol\beta}$ is the same as if $\boldsymbol\rho_0$ were known. Joint estimation of the autoregressive coefficients then affects inference on $\boldsymbol\beta$ only through higher-order terms, which can matter in short series. Under conditional heteroskedasticity, the blocks need not vanish.
\end{remark}

\begin{remark}[Intercept normalization]\label{rem:intercept}
If $Q_\tau(\varepsilon_{it}\mid\mathcal F_{t-1})=q_i$, the model can be rewritten with innovations $\varepsilon_{it}-q_i$, errors $u_{it}-q_i/(1-\sum_j\rho_{0j})$, and panel-specific intercepts shifted by $q_i/(1-\sum_j\rho_{0j})$. A1 therefore requires that the design contain a constant for each panel when the $q_i$ differ across panels, or a common intercept when they are equal, as under the identically distributed innovations of the simulations.
\end{remark}

\begin{remark}[Unbalanced panels and gaps]\label{rem:gaps}
The arguments extend to a fixed number of uninterrupted segments whose lengths grow proportionally to $T$, provided the corresponding design, identification, and limiting-matrix conditions hold over the contributing observations. The sums then run over the contributing observations of each segment, and lags are formed within segments.
\end{remark}

\begin{remark}[Reference distribution]
Theorem~\ref{thm:co} justifies normal approximations for Wald statistics once $\mathbf H$ and $\mathbf M$ are consistently estimated. The $t_{T-p}$ reference distribution used for PCSE and DK tests is a finite-sample convention and is not implied by the theorem.
\end{remark}

\subsection{First-order equivalence of the PW and CO estimators}\label{app:pw}

For a panel without gaps, the PW criterion (\ref{eq:pw}) can be written as
\[
S_{\mathrm{PW},T}(\boldsymbol\theta)=S_{\mathrm{CO},T}(\boldsymbol\theta)+B_T(\boldsymbol\theta),\qquad
B_T(\boldsymbol\theta)=\sum_{i=1}^N\sum_{t=1}^kc_\tau\{\widetilde r_{it}(\boldsymbol\theta)\},
\]
where $S_{\mathrm{CO},T}=S_T$ is the CO criterion of Section~\ref{app:co} and $\widetilde{\mathbf r}_i(\boldsymbol\theta)=(\widetilde r_{i1}(\boldsymbol\theta),\ldots,\widetilde r_{ik}(\boldsymbol\theta))'=\mathbf P(\boldsymbol\rho)\{\mathbf y_{i,1:k}-\mathbf X_{i,1:k}\boldsymbol\beta\}$ collects the transformed initial residuals, with $\mathbf y_{i,1:k}=(y_{i1},\ldots,y_{ik})'$ and $\mathbf X_{i,1:k}$ the corresponding regressor rows. Substituting the model,
\begin{equation}\label{eq:A_init}
\widetilde{\mathbf r}_i(\boldsymbol\theta)=\mathbf P(\boldsymbol\rho)\{\mathbf u_{i,1:k}-\mathbf X_{i,1:k}\mathbf a\},\qquad \mathbf u_{i,1:k}=(u_{i1},\ldots,u_{ik})'.
\end{equation}
Let $\widehat{\boldsymbol\theta}_{\mathrm{PW}}$ denote any minimizer of $S_{\mathrm{PW},T}$ over $\mathbb R^p\times\mathcal R$ and $\widehat{\boldsymbol\theta}_{\mathrm{CO}}$ the CO estimator of Theorem~\ref{thm:co}. The whitening identity $\mathbf P\boldsymbol\Gamma_k\mathbf P'=\mathbf I_k$ does not determine $\mathbf P$ uniquely, so its regularity is stated explicitly.

\begin{itemize}
\item[A6] (Transformation.) $\mathbf P(\boldsymbol\rho)$ satisfies $\mathbf P(\boldsymbol\rho)\boldsymbol\Gamma_k(\boldsymbol\rho)\mathbf P(\boldsymbol\rho)'=\mathbf I_k$ and is continuously differentiable on an open set containing $\mathcal R$.
\end{itemize}

A6 holds for the transformation used by \texttt{xtqregark}, the inverse of the lower-triangular Cholesky factor of $\boldsymbol\Gamma_k(\boldsymbol\rho)$: $\boldsymbol\Gamma_k(\boldsymbol\rho)$ is a smooth, positive definite function of $\boldsymbol\rho$ on the stationarity region, and the Cholesky factor and its inverse are smooth functions of a positive definite matrix. By compactness of $\mathcal R$, $\sup_{\mathcal R}\|\mathbf P(\boldsymbol\rho)\|<\infty$, and $\mathbf P$ is Lipschitz on a closed ball around $\boldsymbol\rho_0$ contained in that open set.

The argument does not require the transformed initial residuals to satisfy the conditional quantile restriction; as noted in Section~\ref{sec:asymp}, that restriction generally fails for them in finite samples. What matters is that $B_T$ does not alter the localized limiting criterion.

\begin{lemma}\label{lem:A_init}
Under A1--A6, (i) $B_T(\boldsymbol\theta_0)=O_p(1)$; (ii) there is a random variable $\Xi_T=O_p(1)$ and a $\bar\eta>0$ such that $|B_T(\boldsymbol\theta)-B_T(\boldsymbol\theta_0)|\le\Xi_T\,T^{-1/2}|\mathbf D_T(\boldsymbol\theta-\boldsymbol\theta_0)|$ for all $\boldsymbol\theta$ with $|\boldsymbol\rho-\boldsymbol\rho_0|\le\bar\eta$; and (iii) for every $K<\infty$, $\sup_{|\boldsymbol\delta|\le K}|B_T(\boldsymbol\theta_0+\mathbf D_T^{-1}\boldsymbol\delta)-B_T(\boldsymbol\theta_0)|=O_p(T^{-1/2})$.
\end{lemma}

\begin{proof}
(i) Since $0\le c_\tau(v)\le|v|$, $B_T(\boldsymbol\theta_0)\le\sum_i|\mathbf P(\boldsymbol\rho_0)\mathbf u_{i,1:k}|\le C\sum_i|\mathbf u_{i,1:k}|$, a sum of $N$ terms with finite expectation under A2.

(ii) The check loss is Lipschitz with constant $\max(\tau,1-\tau)\le1$, so $|B_T(\boldsymbol\theta)-B_T(\boldsymbol\theta_0)|\le\sum_i|\widetilde{\mathbf r}_i(\boldsymbol\theta)-\widetilde{\mathbf r}_i(\boldsymbol\theta_0)|$. By (\ref{eq:A_init}),
\[
\widetilde{\mathbf r}_i(\boldsymbol\theta)-\widetilde{\mathbf r}_i(\boldsymbol\theta_0)=\{\mathbf P(\boldsymbol\rho)-\mathbf P(\boldsymbol\rho_0)\}\mathbf u_{i,1:k}-\mathbf P(\boldsymbol\rho)\mathbf X_{i,1:k}\mathbf a.
\]
Choose $\bar\eta$ so that the closed ball of radius $\bar\eta$ around $\boldsymbol\rho_0$ lies in the open set of A6. On that ball, A6 gives $\|\mathbf P(\boldsymbol\rho)-\mathbf P(\boldsymbol\rho_0)\|\le C|\boldsymbol\rho-\boldsymbol\rho_0|=CT^{-1/2}|\boldsymbol\delta_\rho|$, where $\boldsymbol\delta=\mathbf D_T(\boldsymbol\theta-\boldsymbol\theta_0)$. By A4(i), each element of $\mathbf X_{i,1:k}$ satisfies $|x_{it,l}|\le CT^{a_l}$, whereas the corresponding element of $\mathbf a$ is $T^{-1/2-a_l}\delta_{\beta,l}$, so $|\mathbf X_{i,1:k}\mathbf a|\le CT^{-1/2}|\boldsymbol\delta_\beta|$. Hence
\[
|B_T(\boldsymbol\theta)-B_T(\boldsymbol\theta_0)|\le CT^{-1/2}|\boldsymbol\delta|\sum_i(1+|\mathbf u_{i,1:k}|)=\Xi_T\,T^{-1/2}|\boldsymbol\delta|,
\]
with $\Xi_T=C\sum_i(1+|\mathbf u_{i,1:k}|)=O_p(1)$.

(iii) For $|\boldsymbol\delta|\le K$ and $T$ large, $|\boldsymbol\rho-\boldsymbol\rho_0|\le KT^{-1/2}\le\bar\eta$, so (ii) gives the bound $\Xi_TKT^{-1/2}$.
\end{proof}

The bound in (ii) uses only the order of magnitude permitted by A4(i). It therefore also covers initial observations of later segments, whose trend regressors can be of order $T$ (Remark~\ref{rem:gaps}).

\begin{lemma}\label{lem:A_pwcons}
Under A1--A6, $\widehat{\boldsymbol\rho}_{\mathrm{PW}}\xrightarrow{p}\boldsymbol\rho_0$ and $T^{-1/2}|\mathbf D_\beta(\widehat{\boldsymbol\beta}_{\mathrm{PW}}-\boldsymbol\beta_0)|\xrightarrow{p}0$.
\end{lemma}

\begin{proof}
Because $\widehat{\boldsymbol\theta}_{\mathrm{PW}}$ minimizes $S_{\mathrm{PW},T}$ and $B_T\ge0$,
\[
S_{\mathrm{CO},T}(\widehat{\boldsymbol\theta}_{\mathrm{PW}})-S_{\mathrm{CO},T}(\boldsymbol\theta_0)\le B_T(\boldsymbol\theta_0)-B_T(\widehat{\boldsymbol\theta}_{\mathrm{PW}})\le B_T(\boldsymbol\theta_0).
\]
In the notation of Lemma~\ref{lem:A_consistency}, this is $G_T(\widehat{\boldsymbol\alpha}_{\mathrm{PW}},\widehat{\boldsymbol\rho}_{\mathrm{PW}})\le T^{-1}B_T(\boldsymbol\theta_0)=O_p(T^{-1})$ by Lemma~\ref{lem:A_init}(i). The proof of Lemma~\ref{lem:A_consistency} establishes the following separation property of the CO criterion. For every $\eta'>0$ there are $\eta>0$ and $\kappa^*>0$ such that
\[
\inf\{G_T(\boldsymbol\alpha,\boldsymbol\rho):\ |\boldsymbol\rho-\boldsymbol\rho_0|\ge\eta\ \text{or}\ |\boldsymbol\alpha|\ge\eta'\}\ge\kappa^*-o_p(1).
\]
For $|\boldsymbol\rho-\boldsymbol\rho_0|\ge\eta$, this is Step 3. For $|\boldsymbol\rho-\boldsymbol\rho_0|<\eta$ and $\eta'\le|\boldsymbol\alpha|\le A$, it is Step 4. For $|\boldsymbol\alpha|\ge A$, Step 2 and convexity give $G_T(\boldsymbol\alpha,\boldsymbol\rho)\ge G_T(\mathbf 0,\boldsymbol\rho)+\tfrac12$, and $G_T(\mathbf 0,\boldsymbol\rho)\ge\bar G_T(\mathbf 0,\boldsymbol\rho)-o_p(1)\ge-o_p(1)$ uniformly in $\boldsymbol\rho$ by Step 1, because $\bar G_T(\mathbf 0,\boldsymbol\rho)=T^{-1}\sum_{i,t}E\ell_{it}(\mathbf U_{it}'\mathbf b)\ge0$. Since $G_T(\widehat{\boldsymbol\alpha}_{\mathrm{PW}},\widehat{\boldsymbol\rho}_{\mathrm{PW}})\le T^{-1}B_T(\boldsymbol\theta_0)=o_p(1)$, with probability approaching one the PW estimates do not lie in that region, which is the claim.
\end{proof}

\begin{theorem}\label{thm:pw}
Under A1--A6,
\[
\mathbf D_T(\widehat{\boldsymbol\theta}_{\mathrm{PW}}-\boldsymbol\theta_0)=\mathbf H^{-1}\mathbf W_T+o_p(1),\qquad\text{so that}\qquad \mathbf D_T(\widehat{\boldsymbol\theta}_{\mathrm{PW}}-\widehat{\boldsymbol\theta}_{\mathrm{CO}})\xrightarrow{p}\mathbf 0,
\]
and the PW estimator has the limiting distribution of Theorem~\ref{thm:co}.
\end{theorem}

\begin{proof}
Let $\widehat{\boldsymbol\delta}=\mathbf D_T(\widehat{\boldsymbol\theta}_{\mathrm{PW}}-\boldsymbol\theta_0)$, and let $Z_T(\boldsymbol\delta;\boldsymbol\rho)$ be as in Lemma~\ref{lem:A_expand}, so that $S_{\mathrm{CO},T}(\boldsymbol\theta_0+\mathbf D_T^{-1}\boldsymbol\delta)-S_{\mathrm{CO},T}(\boldsymbol\theta_0)=Z_T(\boldsymbol\delta;\boldsymbol\rho_0+T^{-1/2}\boldsymbol\delta_\rho)$.

\emph{Tightness.} Let $\eta\le\bar\eta$ and $\lambda>0$ be as in the proof of Theorem~\ref{thm:co}. That proof shows that for every $\epsilon>0$ there is $K$ such that, with probability at least $1-\epsilon$ for large $T$, $Z_T(\boldsymbol\delta;\boldsymbol\rho)\ge\lambda K^2/4$ for all $|\boldsymbol\delta|=K$ and $|\boldsymbol\rho-\boldsymbol\rho_0|\le\eta$. Because $Z_T(\cdot;\boldsymbol\rho)$ is convex with $Z_T(\mathbf 0;\boldsymbol\rho)=0$, on the same event
\[
Z_T(\boldsymbol\delta;\boldsymbol\rho)\ge\frac{|\boldsymbol\delta|}{K}Z_T\!\left(\frac{K\boldsymbol\delta}{|\boldsymbol\delta|};\boldsymbol\rho\right)\ge\frac{\lambda K}{4}|\boldsymbol\delta|\qquad\text{for all }|\boldsymbol\delta|\ge K.
\]
By the minimizing property of $\widehat{\boldsymbol\theta}_{\mathrm{PW}}$ and Lemma~\ref{lem:A_init}(ii), whenever $|\widehat{\boldsymbol\rho}_{\mathrm{PW}}-\boldsymbol\rho_0|\le\eta$,
\[
Z_T(\widehat{\boldsymbol\delta};\widehat{\boldsymbol\rho}_{\mathrm{PW}})=S_{\mathrm{CO},T}(\widehat{\boldsymbol\theta}_{\mathrm{PW}})-S_{\mathrm{CO},T}(\boldsymbol\theta_0)\le B_T(\boldsymbol\theta_0)-B_T(\widehat{\boldsymbol\theta}_{\mathrm{PW}})\le\Xi_T\,T^{-1/2}|\widehat{\boldsymbol\delta}|.
\]
If $|\widehat{\boldsymbol\delta}|\ge K$ on the event above, the two displays together imply $\lambda K/4\le\Xi_TT^{-1/2}$, an event whose probability tends to zero because $\Xi_T=O_p(1)$. Since $|\widehat{\boldsymbol\rho}_{\mathrm{PW}}-\boldsymbol\rho_0|\le\eta$ with probability approaching one by Lemma~\ref{lem:A_pwcons}, $P(|\widehat{\boldsymbol\delta}|\ge K)\le2\epsilon$ for large $T$. Hence $\widehat{\boldsymbol\delta}=O_p(1)$.

\emph{Common quadratic approximation.} By the proof of Theorem~\ref{thm:co} and Lemma~\ref{lem:A_init}(iii), for every $K$,
\[
\sup_{|\boldsymbol\delta|\le K}\left|S_{\mathrm{PW},T}(\boldsymbol\theta_0+\mathbf D_T^{-1}\boldsymbol\delta)-S_{\mathrm{PW},T}(\boldsymbol\theta_0)+\boldsymbol\delta'\mathbf W_T-\tfrac12\boldsymbol\delta'\mathbf H\boldsymbol\delta\right|\xrightarrow{p}0.
\]
This is the same local approximation as for the CO criterion. Because $\widehat{\boldsymbol\delta}$ minimizes the PW criterion and is tight, the argument in the proof of Theorem~\ref{thm:co} gives $\widehat{\boldsymbol\delta}=\mathbf H^{-1}\mathbf W_T+o_p(1)$. Subtracting the representation of Theorem~\ref{thm:co} yields $\mathbf D_T(\widehat{\boldsymbol\theta}_{\mathrm{PW}}-\widehat{\boldsymbol\theta}_{\mathrm{CO}})=o_p(1)$.
\end{proof}

\begin{remark}[Finite-sample differences]
Theorem~\ref{thm:pw} concerns first-order behavior only. The initial-observation losses perturb the criterion by $O_p(T^{-1/2})$ on the local scale, so the efficiency differences between PW and CO observed in short, persistent series (Section~\ref{sec:simresults}) are of higher order. They are compatible with the theorem and are not explained by it.
\end{remark}

\subsection{Consistency of the covariance estimators}\label{app:vce}

This section establishes consistency of the bread (\ref{eq:bread}), of DK($L$) with a fixed bandwidth $L$, and of PCSE, on the normalized scale
\[
\mathbf D_T\widehat{\mathbf V}\mathbf D_T\xrightarrow{p}\mathbf H^{-1}\mathbf M\mathbf H^{-1},
\]
which is the covariance matrix of the limiting distribution in Theorems~\ref{thm:co} and \ref{thm:pw}. The unnormalized matrices in Section~\ref{sec:vce} are computed in finite samples; $\mathbf D_T$ enters only to state their limits. DK with a growing bandwidth, including DK(NW), requires control of an increasing number of lag-estimation and plug-in errors and is not covered here.

\paragraph{Fitted quantities.} Let $\widehat{\boldsymbol\theta}$ denote the CO or PW estimator, so that $\widehat{\boldsymbol\delta}=\mathbf D_T(\widehat{\boldsymbol\theta}-\boldsymbol\theta_0)=O_p(1)$ by Theorems~\ref{thm:co} and \ref{thm:pw}. For complete-lag observations, (\ref{eq:A_resid})--(\ref{eq:A_local}) give the fitted residual $\widehat r_{it}=\varepsilon_{it}-T^{-1/2}\mathbf G_{it}(\widehat{\boldsymbol\rho})'\widehat{\boldsymbol\delta}$ and the fitted score $\widehat\psi_{it}=\tau-I(\widehat r_{it}<0)$. The fitted derivative $\widehat{\mathbf g}_{it}=\mathbf g_{it}(\widehat{\boldsymbol\theta})$ satisfies $T^{1/2}\mathbf D_T^{-1}\widehat{\mathbf g}_{it}=\widehat{\mathbf G}_{it}$, where
\[
\widehat{\mathbf G}_{it}=\Big(\boldsymbol\xi_{it}(\widehat{\boldsymbol\rho})',\ \big[u_{i,t-j}-T^{-1/2}\bar{\mathbf X}_{it,j}'\widehat{\boldsymbol\delta}_\beta\big]_{j=1}^k\Big)',
\]
because $\widehat u_{i,t-j}=u_{i,t-j}-\mathbf x_{i,t-j}'\widehat{\mathbf a}$. Write $\mathbf G_{it}=\mathbf G_{it}(\boldsymbol\rho_0)$ and $\mathbf A_t=\sum_i\psi_{it}\mathbf G_{it}$, so that $\mathbf D_T^{-1}\mathbf h_t=T^{-1/2}\mathbf A_t$, and let $\widehat{\mathbf A}_t=\sum_i\widehat\psi_{it}\widehat{\mathbf G}_{it}$.

\paragraph{Additional assumptions.}
\begin{itemize}
\item[A7] (Bandwidth.) There is a nonrandom sequence $c_T$ with $c_T\to0$ and $T^{1/2}c_T\to\infty$ such that the bandwidth $\widehat c_T$ used in (\ref{eq:bread}) satisfies $\widehat c_T/c_T\xrightarrow{p}1$.
\item[A8] (PCSE.) (i) For all $i,j$ and $t$, $E(\psi_{it}\psi_{jt}\mid\mathcal F_{t-1})=\sigma_{ij}$, a nonrandom constant. (ii) For all $i,j$, $T^{-1}\sum_t\mathbf G_{it}\mathbf G_{jt}'\xrightarrow{p}\mathbf Q_{ij}$, a nonrandom matrix.
\end{itemize}

For the Hall--Sheather construction of Section~\ref{sec:vce}, A7 holds with $c_T=\kappa_0\{\Phi^{-1}(\tau+h_T)-\Phi^{-1}(\tau-h_T)\}$ if $\widehat\kappa\xrightarrow{p}\kappa_0\in(0,\infty)$. For a fixed interior quantile, $c_T$ is then proportional to $h_T\propto T^{-1/3}$, so that $c_T\to0$ and $T^{1/2}c_T\to\infty$. The convergence of $\widehat\kappa$ is assumed here rather than proved.

A8(i) is the conditional factorization required by the PCSE construction. Because $\mathbf G_{it}$ and $\mathbf G_{jt}$ are $\mathcal F_{t-1}$-measurable for complete-lag observations, it implies
\begin{equation}\label{eq:A_fact}
E(\psi_{it}\psi_{jt}\mathbf G_{it}\mathbf G_{jt}')=\sigma_{ij}E(\mathbf G_{it}\mathbf G_{jt}'),
\end{equation}
which is the separation of score covariance from design cross-products in (\ref{eq:pcse}). It does not require the mean-zero condition of Remark~\ref{rem:block}. A8(ii) extends A4(ii) and A5 to cross-panel products. In the balanced setting considered here, every pair of panels overlaps in all $T-k$ complete-lag periods.

\begin{lemma}[Localization]\label{lem:A_loc}
Fix $K<\infty$ and let $\bar d_{it}=CKT^{-1/2}(1+|\mathbf U_{it}|)$, which is $\mathcal F_{t-1}$-measurable. On the event $\{|\widehat{\boldsymbol\delta}|\le K\}$, for all complete-lag observations, (i) $|\widehat r_{it}-\varepsilon_{it}|\le\bar d_{it}$; (ii) $|\widehat\psi_{it}-\psi_{it}|\le I(|\varepsilon_{it}|\le\bar d_{it})$; and (iii) $|\widehat{\mathbf G}_{it}-\mathbf G_{it}|\le CKT^{-1/2}$. Moreover, for any $c\ge0$ and any nonnegative $\mathcal F_{t-1}$-measurable $w_{it}$, A3(i) gives
\begin{equation}\label{eq:A_band}
E\{I(c-\bar d_{it}\le|\varepsilon_{it}|\le c+\bar d_{it})\,w_{it}\}\le4\bar f\,E(\bar d_{it}w_{it}).
\end{equation}
\end{lemma}

\begin{proof}
(i) follows from $|\mathbf G_{it}(\boldsymbol\rho)|\le C(1+|\mathbf U_{it}|)$ for $\boldsymbol\rho\in\mathcal R$. (ii) follows from (i), since the signs of $\widehat r_{it}$ and $\varepsilon_{it}$ can differ only if $|\varepsilon_{it}|\le|\widehat r_{it}-\varepsilon_{it}|$. For (iii), $\boldsymbol\xi_{it}(\widehat{\boldsymbol\rho})-\boldsymbol\xi_{it}(\boldsymbol\rho_0)=-T^{-1/2}\sum_j\widehat\delta_{\rho,j}\bar{\mathbf X}_{it,j}$ and the lag components differ by $T^{-1/2}\bar{\mathbf X}_{it,j}'\widehat{\boldsymbol\delta}_\beta$, and the $\bar{\mathbf X}_{it,j}$ are bounded by A4(i). For (\ref{eq:A_band}), condition on $\mathcal F_{t-1}$ and use A3(i).
\end{proof}

The bounds are stated on a fixed normalized neighborhood rather than through $\max_{i,t}|\widehat r_{it}-\varepsilon_{it}|$, which need not be $O_p(T^{-1/2})$ because $\max_{i,t}|\mathbf U_{it}|$ need not be bounded in probability. Throughout the proofs below, $P(|\widehat{\boldsymbol\delta}|>K)$ can be made arbitrarily small by the choice of $K$, so it suffices to establish each convergence on $\{|\widehat{\boldsymbol\delta}|\le K\}$. The bound $\bar d_{it}$ is $\mathcal F_{t-1}$-measurable even though $\widehat r_{it}$ is not.

\paragraph{Transformed initial observations.} Under PW estimation, the $Nk$ transformed initial observations (or $k$ per uninterrupted segment) also enter (\ref{eq:bread})--(\ref{eq:dk}). Their normalized derivatives are bounded by $C(1+|\mathbf u_{i,1:k}|)$ under A6, their scores are bounded, and their kernel weights are at most $1/(2\widehat c_T)$. Their total contribution to $\mathbf D_T^{-1}\widehat{\mathbf H}\mathbf D_T^{-1}$ is therefore $O_p\{(Tc_T)^{-1}\}=o_p(1)$, and their contribution to the normalized meats is $O_p(T^{-1/2})$. They are omitted from the sums below.

\begin{lemma}[Bread]\label{lem:A_bread}
Under A1--A5 and A7 (and A6 for PW), $\mathbf D_T^{-1}\widehat{\mathbf H}\mathbf D_T^{-1}\xrightarrow{p}\mathbf H$.
\end{lemma}

\begin{proof}
By the preceding paragraph, $\mathbf D_T^{-1}\widehat{\mathbf H}\mathbf D_T^{-1}=\widehat{\mathbf H}_T(\widehat c_T)+o_p(1)$, where
\[
\widehat{\mathbf H}_T(c)=T^{-1}\sum_{i,t}\frac{I(|\widehat r_{it}|\le c)}{2c}\widehat{\mathbf G}_{it}\widehat{\mathbf G}_{it}',\qquad
\widetilde{\mathbf H}_T(c)=T^{-1}\sum_{i,t}\frac{I(|\varepsilon_{it}|\le c)}{2c}\mathbf G_{it}\mathbf G_{it}'.
\]
It suffices to show $\boldsymbol\lambda'\widehat{\mathbf H}_T(\widehat c_T)\boldsymbol\lambda\xrightarrow{p}\boldsymbol\lambda'\mathbf H\boldsymbol\lambda$ for each fixed $\boldsymbol\lambda$; each summand of these quadratic forms is nonnegative.

\emph{Oracle with a nonrandom bandwidth.} For $c=c_T$, A3(ii) gives $E\{I(|\varepsilon_{it}|\le c)\mid\mathcal F_{t-1}\}/(2c)=f_{it}(0\mid\mathcal F_{t-1})+O(Lc)$. Hence the sum of the conditional expectations of the summands of $\widetilde{\mathbf H}_T(c_T)$ equals $T^{-1}\sum_{i,t}f_{it}(0\mid\mathcal F_{t-1})\mathbf G_{it}\mathbf G_{it}'+O_p(c_T)$, which converges to $\mathbf H$ by A5(i). The centered terms, aggregated over $i$ at each $t$, form a martingale difference array whose second moments are bounded by $CT^{-2}\sum_{i,t}E\{I(|\varepsilon_{it}|\le c_T)|\mathbf G_{it}|^4\}/c_T^2\le CT^{-2}\bar f\sum_{i,t}E|\mathbf G_{it}|^4/c_T=O\{(Tc_T)^{-1}\}$, using $E|\mathbf U_{it}|^4<\infty$ from A2. Thus $\widetilde{\mathbf H}_T(c_T)\xrightarrow{p}\mathbf H$. The same argument applies to any nonrandom $c=\gamma c_T$ with fixed $\gamma>0$.

\emph{Fitted residuals and derivatives.} Fix $\gamma>0$ and $c=\gamma c_T$. On $\{|\widehat{\boldsymbol\delta}|\le K\}$, Lemma~\ref{lem:A_loc}(i) gives $|I(|\widehat r_{it}|\le c)-I(|\varepsilon_{it}|\le c)|\le I(c-\bar d_{it}\le|\varepsilon_{it}|\le c+\bar d_{it})$. By (\ref{eq:A_band}),
\[
E\,T^{-1}\sum_{i,t}\frac{I(c-\bar d_{it}\le|\varepsilon_{it}|\le c+\bar d_{it})}{2c}|\mathbf G_{it}|^2\le\frac{CK}{T^{1/2}c}\,T^{-1}\sum_{i,t}E(1+|\mathbf U_{it}|)^3=O\{(T^{1/2}c_T)^{-1}\}\to0.
\]
This is a weighted-average argument; it does not use the maximum residual error. By Lemma~\ref{lem:A_loc}(iii), replacing $\mathbf G_{it}$ by $\widehat{\mathbf G}_{it}$ changes each summand by at most
\[
CKT^{-1/2}(1+|\mathbf U_{it}|)\,I(|\widehat r_{it}|\le c)/(2c).
\] The resulting average is $O_p(T^{-1/2})$, because the average of $(1+|\mathbf U_{it}|)I(|\widehat r_{it}|\le c)/(2c)$ is $O_p(1)$ by the oracle argument and the indicator bound just given. Hence $\widehat{\mathbf H}_T(\gamma c_T)-\widetilde{\mathbf H}_T(\gamma c_T)\xrightarrow{p}0$, and so $\widehat{\mathbf H}_T(\gamma c_T)\xrightarrow{p}\mathbf H$ for each fixed $\gamma>0$.

\emph{Random bandwidth.} Fix $\epsilon\in(0,1)$. By A7, $(1-\epsilon)c_T\le\widehat c_T\le(1+\epsilon)c_T$ with probability approaching one. On that event, because the indicators are monotone in $c$ and the summands of the quadratic form are nonnegative,
\[
\frac{1-\epsilon}{1+\epsilon}\,\boldsymbol\lambda'\widehat{\mathbf H}_T\{(1-\epsilon)c_T\}\boldsymbol\lambda\le\boldsymbol\lambda'\widehat{\mathbf H}_T(\widehat c_T)\boldsymbol\lambda\le\frac{1+\epsilon}{1-\epsilon}\,\boldsymbol\lambda'\widehat{\mathbf H}_T\{(1+\epsilon)c_T\}\boldsymbol\lambda.
\]
Both bounds converge in probability to multiples of $\boldsymbol\lambda'\mathbf H\boldsymbol\lambda$ that tend to it as $\epsilon\to0$, which proves the lemma.
\end{proof}

\begin{lemma}[Meat]\label{lem:A_meat}
Under A1--A5 (and A6 for PW):
\begin{itemize}
\item[(i)] $T^{-1}\sum_t\mathbf A_t\mathbf A_t'\xrightarrow{p}\mathbf M$, and $T^{-1}\sum_{t>j}\mathbf A_t\mathbf A_{t-j}'\xrightarrow{p}\mathbf 0$ for each fixed $j\ge1$;
\item[(ii)] $T^{-1}\sum_t|\widehat{\mathbf A}_t-\mathbf A_t|^2\xrightarrow{p}0$ and $T^{-1}\sum_t|\mathbf A_t|^2=O_p(1)$;
\item[(iii)] under A8, $T^{-1}\sum_t\psi_{it}\psi_{jt}\xrightarrow{p}\sigma_{ij}$, $T^{-1}\sum_t(\widehat\psi_{it}\widehat\psi_{jt}-\psi_{it}\psi_{jt})\xrightarrow{p}0$, $T^{-1}\sum_t(\widehat{\mathbf G}_{it}\widehat{\mathbf G}_{jt}'-\mathbf G_{it}\mathbf G_{jt}')\xrightarrow{p}\mathbf 0$, and $\mathbf M=\sum_{i,j}\sigma_{ij}\mathbf Q_{ij}$.
\end{itemize}
\end{lemma}

\begin{proof}
(i) Since $E(\mathbf A_t\mid\mathcal F_{t-1})=\mathbf 0$, the matrices $\mathbf A_t\mathbf A_t'-E(\mathbf A_t\mathbf A_t'\mid\mathcal F_{t-1})$ and, for $j\ge1$, $\mathbf A_t\mathbf A_{t-j}'$ are martingale differences. For each matrix element, let $Z_{Tt}$ denote the corresponding centered lag-0 contribution or fixed-lag contribution. Under A2 and the bounded normalized deterministic regressors, $\sup_{T,t}E|Z_{Tt}|^2<\infty$. Since these contributions are martingale differences, they are uncorrelated across time, and
\[
E\Big|T^{-1}\sum_tZ_{Tt}\Big|^2=T^{-2}\sum_tE|Z_{Tt}|^2=O(T^{-1}).
\]
Their averages therefore converge to zero in probability. The lag-0 conclusion follows from A5(ii).

(ii) On $\{|\widehat{\boldsymbol\delta}|\le K\}$, Lemma~\ref{lem:A_loc} gives $|\widehat{\mathbf A}_t-\mathbf A_t|\le\sum_i\{I(|\varepsilon_{it}|\le\bar d_{it})|\widehat{\mathbf G}_{it}|+CKT^{-1/2}\}$. Hence, by (\ref{eq:A_band}) with $c=0$ and fixed $N$,
\[
E\Big[I\{|\widehat{\boldsymbol\delta}|\le K\}\,T^{-1}\sum_t|\widehat{\mathbf A}_t-\mathbf A_t|^2\Big]\le CT^{-1}\sum_{i,t}E\{\bar d_{it}(1+|\mathbf U_{it}|)^2\}+CK^2T^{-1}=O_K(T^{-1/2}).
\]
Markov's inequality establishes convergence to zero on the localization event. Since $\widehat{\boldsymbol\delta}=O_p(1)$, the probability of its complement can be made arbitrarily small by choosing $K$ sufficiently large, proving the first claim. The second claim follows from $|\mathbf A_t|\le C\sum_i(1+|\mathbf U_{it}|)$ and A2.

(iii) Under A8(i), $\psi_{it}\psi_{jt}-\sigma_{ij}$ is a bounded martingale difference, so its average converges to zero. By Lemma~\ref{lem:A_loc}(ii), $|\widehat\psi_{it}\widehat\psi_{jt}-\psi_{it}\psi_{jt}|\le I(|\varepsilon_{it}|\le\bar d_{it})+I(|\varepsilon_{jt}|\le\bar d_{jt})$, so on the localization event the average is bounded by a dominating expression with predictable thresholds, $T^{-1}\sum_t\{I(|\varepsilon_{it}|\le\bar d_{it})+I(|\varepsilon_{jt}|\le\bar d_{jt})\}$, whose expectation is $O(KT^{-1/2})$ by (\ref{eq:A_band}). Lemma~\ref{lem:A_loc}(iii) gives $|\widehat{\mathbf G}_{it}\widehat{\mathbf G}_{jt}'-\mathbf G_{it}\mathbf G_{jt}'|\le CKT^{-1/2}(1+|\mathbf U_{it}|+|\mathbf U_{jt}|)+CK^2T^{-1}$, whose average is $O_p(T^{-1/2})$. Finally, because $\mathbf G_{it}$ is $\mathcal F_{t-1}$-measurable, A8(i) gives
\[
E(\mathbf A_t\mathbf A_t'\mid\mathcal F_{t-1})=\sum_{i,j}\sigma_{ij}\mathbf G_{it}\mathbf G_{jt}'.
\]
Averaging over $t$, A5(ii) makes the left-hand side converge in probability to $\mathbf M$, while A8(ii) makes the right-hand side converge to $\sum_{i,j}\sigma_{ij}\mathbf Q_{ij}$. Consequently, $\mathbf M=\sum_{i,j}\sigma_{ij}\mathbf Q_{ij}$.
\end{proof}

\begin{theorem}\label{thm:vce}
Let $\widehat{\boldsymbol\theta}$ be the CO estimator under A1--A5 and A7, or the PW estimator under A1--A7.
\begin{itemize}
\item[(i)] For each fixed $L\ge0$, $\mathbf D_T\widehat{\mathbf V}_{\mathrm{DK}(L)}\mathbf D_T\xrightarrow{p}\mathbf H^{-1}\mathbf M\mathbf H^{-1}$.
\item[(ii)] If, in addition, A8 holds, $\mathbf D_T\widehat{\mathbf V}_{\mathrm{PCSE}}\mathbf D_T\xrightarrow{p}\mathbf H^{-1}\mathbf M\mathbf H^{-1}$.
\end{itemize}
\end{theorem}

\begin{proof}
Write $\mathbf D_T\widehat{\mathbf V}\mathbf D_T=(\mathbf D_T^{-1}\widehat{\mathbf H}\mathbf D_T^{-1})^{-1}(\mathbf D_T^{-1}\widehat{\mathbf M}\mathbf D_T^{-1})(\mathbf D_T^{-1}\widehat{\mathbf H}\mathbf D_T^{-1})^{-1}$. By Lemma~\ref{lem:A_bread} and the positive definiteness of $\mathbf H$, it suffices to show that the normalized meat converges to $\mathbf M$.

(i) Omitting the transformed initial observations,
\[
\mathbf D_T^{-1}\widehat{\mathbf M}_L\mathbf D_T^{-1}=T^{-1}\sum_t\widehat{\mathbf A}_t\widehat{\mathbf A}_t'+\sum_{j=1}^Lw_jT^{-1}\sum_{t>j}(\widehat{\mathbf A}_t\widehat{\mathbf A}_{t-j}'+\widehat{\mathbf A}_{t-j}\widehat{\mathbf A}_t').
\] For each product, the Cauchy--Schwarz inequality and Lemma~\ref{lem:A_meat}(ii) give
\[
\begin{aligned}
\Big|T^{-1}\sum_t(\widehat{\mathbf A}_t\widehat{\mathbf A}_{t-j}'-\mathbf A_t\mathbf A_{t-j}')\Big|
&\le\Big(T^{-1}\sum_t|\widehat{\mathbf A}_t-\mathbf A_t|^2\Big)^{1/2}\\
&\quad\times\Big\{\Big(T^{-1}\sum_t|\widehat{\mathbf A}_t|^2\Big)^{1/2}+\Big(T^{-1}\sum_t|\mathbf A_t|^2\Big)^{1/2}\Big\}\xrightarrow{p}0.
\end{aligned}
\]
Lemma~\ref{lem:A_meat}(i) then shows that the lag-0 term converges to $\mathbf M$ and each of the finitely many lag terms to $\mathbf 0$.

(ii) Omitting the initial observations, and with $T_{ij}=T-k$ in the balanced setting,
\[
\mathbf D_T^{-1}\widehat{\mathbf M}_{\mathrm{PCSE}}\mathbf D_T^{-1}=\sum_{i,j}\widehat\Sigma_{ij}\,T^{-1}\sum_t\widehat{\mathbf G}_{it}\widehat{\mathbf G}_{jt}'.
\] By Lemma~\ref{lem:A_meat}(iii) and A8(ii), $\widehat\Sigma_{ij}\xrightarrow{p}\sigma_{ij}$ and $T^{-1}\sum_t\widehat{\mathbf G}_{it}\widehat{\mathbf G}_{jt}'\xrightarrow{p}\mathbf Q_{ij}$, so the normalized meat converges to $\sum_{i,j}\sigma_{ij}\mathbf Q_{ij}=\mathbf M$.
\end{proof}

\begin{remark}[Scope of the covariance results]\label{rem:vce}
Under correct specification, the complete-lag aggregate contributions are martingale differences, so all population lag covariances are zero. Theorem~\ref{thm:vce}(i) therefore shows that DK(0), DK($k$), and DK($2k$) are first-order equivalent. Their differences in the simulations are finite-sample effects of estimating covariances that are zero in the limit. DK(NW), whose bandwidth grows with $T$, requires a separate argument that controls the accumulated lag-estimation and plug-in errors over $1,\ldots,L_T$; a bound sufficient for each fixed lag need not remain sufficient after summing over an increasing number of lags. PCSE requires A8, but not the mean-zero condition of Remark~\ref{rem:block}. The design in which the innovation correlation increases at the intervention violates A8(i). The scale-change design preserves the conditional score-covariance restriction in A8 at the median, although it remains outside the stationary framework of A2. Neither design is covered by Theorem~\ref{thm:vce}.
\end{remark}

\begin{remark}[Unbalanced panels]
With unbalanced panels or gaps, PCSE additionally requires that each pair of panels overlap in a share of periods bounded away from zero, and that the overlap-specific normalized design products $T^{-1}\sum_{t\in\mathcal T_{ij}}\mathbf G_{it}\mathbf G_{jt}'$ converge. An increasing overlap count $T_{ij}$ alone does not establish these limits.
\end{remark}

\subsection{Reported baseline quantile and approximate uncertainty}\label{app:base}

Theorems~\ref{thm:co}--\ref{thm:vce} concern the structural parameter vector $\boldsymbol\theta$. The intercept reported by \texttt{xtqregark} is a different, postestimation quantity, and this section defines it and describes its uncertainty calculation.

\paragraph{Estimator and target.} Partition the regressors as $\mathbf x_{it}=(\mathbf x_{s,it}',1)'$, where the last column is the common intercept, with coefficient $\beta_{0c}$, and $\mathbf x_{s,it}$ collects all other regressors, including any panel indicators, trend, intervention, and seasonal terms. Let $\boldsymbol\beta_s$ be the corresponding coefficients, and define
\[
w_{it}(\boldsymbol\beta_s)=y_{it}-\mathbf x_{s,it}'\boldsymbol\beta_s,\qquad w_{it}=w_{it}(\boldsymbol\beta_{s0})=\beta_{0c}+u_{it}.
\]
The unadjusted estimate $\widehat b_{\tau}^{\,u}$ is the empirical $\tau$-quantile of $\{w_{it}(\widehat{\boldsymbol\beta}_s)\}$, pooled over all panels and periods. The reported baseline quantile is $\widehat b_\tau=\widehat b_\tau^{\,u}-\widehat q_T$, where $\widehat q_T$ is a simulation-based adjustment for small-sample bias.

Let $F_i(v)=P(\beta_{0c}+u_{it}\le v)$ denote the stationary distribution function for panel $i$, and $\bar F(v)=N^{-1}\sum_iF_i(v)$. The target is
\[
b_\tau=\bar F^{-1}(\tau),
\]
the $\tau$-quantile of the pooled stationary baseline distribution. If panel indicators are included, $\beta_{0c}$ is the intercept of the reference panel and the other panels' level differences are removed through $\mathbf x_{s,it}$. If the $u_{it}$ are identically distributed across panels, as in the simulations, $b_\tau=Q_\tau(\beta_{0c}+u_{it})$ for every $i$. Otherwise, $b_\tau$ is the quantile of a mixture of panel baseline distributions, not the baseline quantile of any single panel.

\begin{itemize}
\item[A9] (Baseline quantile.) (i) Each $F_i$ has a density $f_i$ that is bounded and Lipschitz in a neighborhood of $b_\tau$, and $\bar f(b_\tau)=N^{-1}\sum_if_i(b_\tau)>0$. (ii) The bias adjustment satisfies $\widehat q_T=o_p(T^{-1/2})$.
\end{itemize}

Let $\mathbf D_s$ be the block of $\mathbf D_\beta$ corresponding to $\boldsymbol\beta_s$, and $\boldsymbol\zeta_{it}=T^{1/2}\mathbf D_s^{-1}\mathbf x_{s,it}$, which is bounded by A4(i). Define the density-weighted covariate average
\[
\bar{\mathbf x}_f=\frac{\sum_if_i(b_\tau)\,\bar{\mathbf x}_{s,i}}{\sum_if_i(b_\tau)},\qquad \bar{\mathbf x}_{s,i}=T^{-1}\sum_t\mathbf x_{s,it},
\]
and the oracle quantile term
\[
A_T=-\frac{\widehat F_0(b_\tau)-\tau}{\bar f(b_\tau)},\qquad \widehat F_0(v)=(NT)^{-1}\sum_{i,t}I(w_{it}\le v).
\]

\begin{proposition}\label{prop:base}
Let $\widehat{\boldsymbol\beta}_s$ be the CO or PW estimate under the conditions of Theorem~\ref{thm:co} or \ref{thm:pw}, and suppose A9 holds. Then
\[
\widehat b_\tau-b_\tau=A_T-\bar{\mathbf x}_f'(\widehat{\boldsymbol\beta}_s-\boldsymbol\beta_{s0})+o_p(T^{-1/2}),
\]
and both terms on the right are $O_p(T^{-1/2})$.
\end{proposition}

\begin{proof}
Write $\widehat{\boldsymbol\delta}_s=\mathbf D_s(\widehat{\boldsymbol\beta}_s-\boldsymbol\beta_{s0})=O_p(1)$, so that $\mathbf x_{s,it}'(\widehat{\boldsymbol\beta}_s-\boldsymbol\beta_{s0})=T^{-1/2}\boldsymbol\zeta_{it}'\widehat{\boldsymbol\delta}_s$. For $|s|\le K$ and $|\boldsymbol\delta_s|\le K$, define
\[
\widehat F(s,\boldsymbol\delta_s)=(NT)^{-1}\sum_{i,t}I\{w_{it}\le b_\tau+T^{-1/2}(s+\boldsymbol\zeta_{it}'\boldsymbol\delta_s)\},
\]
the empirical distribution function of the fitted $w_{it}(\widehat{\boldsymbol\beta}_s)$ at $b_\tau+T^{-1/2}s$ when $\widehat{\boldsymbol\delta}_s=\boldsymbol\delta_s$.

\emph{Mean.} By A9(i) and boundedness of $\boldsymbol\zeta_{it}$, uniformly over $|s|,|\boldsymbol\delta_s|\le K$,
\[
E\widehat F(s,\boldsymbol\delta_s)-\tau=T^{-1/2}\Big\{\bar f(b_\tau)s+(NT)^{-1}\sum_{i,t}f_i(b_\tau)\boldsymbol\zeta_{it}'\boldsymbol\delta_s\Big\}+O(T^{-1}).
\]

\emph{Fluctuation.} Let $Y_{it}(s,\boldsymbol\delta_s)=I\{w_{it}\le b_\tau+T^{-1/2}(s+\boldsymbol\zeta_{it}'\boldsymbol\delta_s)\}-I(w_{it}\le b_\tau)$. For fixed $(s,\boldsymbol\delta_s)$, these are indicators of intervals of width $O(T^{-1/2})$, so $E|Y_{it}|=p_T=O(T^{-1/2})$. Under the $\alpha$-mixing condition of A2, $|\operatorname{Cov}(Y_{it},Y_{i',t+m})|\le\min\{p_T,4\alpha(m)\}$. Aggregating over the fixed number of panels at each $t$,
\[
\operatorname{Var}\Big\{\sum_{i,t}Y_{it}\Big\}\le CT\Big[p_T+\sum_{m\ge1}\min\{p_T,4\alpha(m)\}\Big]=o(T),
\]
because $p_T\to0$ and $\sum_m\alpha(m)<\infty$ (dominated convergence). Hence $\widehat F(s,\boldsymbol\delta_s)-\widehat F_0(b_\tau)-\{E\widehat F(s,\boldsymbol\delta_s)-\tau\}=o_p(T^{-1/2})$ for each $(s,\boldsymbol\delta_s)$. The indicators are monotone in $s$, and a change of $\gamma$ in $\boldsymbol\delta_s$ shifts each threshold by at most $CT^{-1/2}\gamma$. A finite grid with mesh $\gamma$, combined with the mean expansion, therefore makes the approximation uniform over $|s|,|\boldsymbol\delta_s|\le K$ up to $C\gamma T^{-1/2}$, and letting $\gamma\to0$ gives uniformity up to $o_p(T^{-1/2})$.

\emph{Inversion.} Combining the two displays and evaluating at the random $\widehat{\boldsymbol\delta}_s$, which is bounded by $K$ with probability arbitrarily close to one,
\[
\widehat F(s,\widehat{\boldsymbol\delta}_s)-\tau=\{\widehat F_0(b_\tau)-\tau\}+T^{-1/2}\bar f(b_\tau)\{s+T^{1/2}\bar{\mathbf x}_f'(\widehat{\boldsymbol\beta}_s-\boldsymbol\beta_{s0})\}+o_p(T^{-1/2})
\]
uniformly in $|s|\le K$, using $(NT)^{-1}\sum_{i,t}f_i(b_\tau)\boldsymbol\zeta_{it}'\widehat{\boldsymbol\delta}_s=T^{1/2}\bar f(b_\tau)\bar{\mathbf x}_f'(\widehat{\boldsymbol\beta}_s-\boldsymbol\beta_{s0})$. Since $\widehat F_0(b_\tau)-\tau=O_p(T^{-1/2})$ by the same covariance bound with $p_T$ replaced by one, the right side changes sign within $|s|\le K$ for $K$ large, so $T^{1/2}(\widehat b_\tau^{\,u}-b_\tau)=O_p(1)$. Define
\[
s_T^\star=-\frac{T^{1/2}\{\widehat F_0(b_\tau)-\tau\}}{\bar f(b_\tau)}-T^{1/2}\bar{\mathbf x}_f'(\widehat{\boldsymbol\beta}_s-\boldsymbol\beta_{s0}),
\]
which is $O_p(1)$. For every fixed $\epsilon>0$, the uniform expansion gives
\[
T^{1/2}\{\widehat F(s_T^\star\pm\epsilon,\widehat{\boldsymbol\delta}_s)-\tau\}=\pm\bar f(b_\tau)\epsilon+o_p(1).
\]
Since $\bar f(b_\tau)>0$, with probability approaching one the empirical distribution is below $\tau$ at the lower endpoint and above $\tau$ at the upper endpoint. Its generalized-inverse quantile therefore lies between these endpoints. Consequently,
\[
T^{1/2}(\widehat b_\tau^{\,u}-b_\tau)-s_T^\star=o_p(1),
\]
yielding the stated representation for $\widehat b_\tau^{\,u}$. The same bracketing applies to the percentile definition used by \texttt{xtqregark}, which averages two adjacent order statistics when $NT\tau$ is an integer: if fewer than $NT\tau$ observations lie at or below the lower endpoint and more than $NT\tau$ lie at or below the upper endpoint, both order statistics lie between the endpoints. No assumption about ties is needed. Assumption A9(ii) transfers the representation to $\widehat b_\tau$. Finally, $\bar{\mathbf x}_f'(\widehat{\boldsymbol\beta}_s-\boldsymbol\beta_{s0})=T^{-1/2}\{(NT)^{-1}\sum_{i,t}f_i(b_\tau)\boldsymbol\zeta_{it}\}'\widehat{\boldsymbol\delta}_s/\bar f(b_\tau)=O_p(T^{-1/2})$.
\end{proof}

The mixed-rate normalization matters in the last step. A trend coefficient converges at rate $T^{3/2}$, but its average regressor grows proportionally to $T$, so its contribution to the reported baseline quantile remains of order $T^{-1/2}$. When the panel baseline densities coincide, $\bar{\mathbf x}_f$ reduces to the ordinary average $\bar{\mathbf x}_s$ of the covariates over all observations. Otherwise, the relevant derivative is the density-weighted average.

\paragraph{The implemented variance.} Let
\[
L_T=A_T-\bar{\mathbf x}_f'(\widehat{\boldsymbol\beta}_s-\boldsymbol\beta_{s0}).
\]
Proposition~\ref{prop:base} establishes $\widehat b_\tau-b_\tau=L_T+o_p(T^{-1/2})$. When the relevant second moments exist, the variance of this leading term is
\[
\operatorname{Var}(L_T)=\operatorname{Var}(A_T)+\bar{\mathbf x}_f'\operatorname{Var}(\widehat{\boldsymbol\beta}_s)\bar{\mathbf x}_f-2\bar{\mathbf x}_f'\mathbf C_T,
\qquad
\mathbf C_T=\operatorname{Cov}(\widehat{\boldsymbol\beta}_s-\boldsymbol\beta_{s0},A_T).
\]
Transferring this identity to an expansion of $\operatorname{Var}(\widehat b_\tau)$ requires additional second-moment control of the remainder. The implemented variance is instead
\[
v_q+\bar{\mathbf x}_s'\widehat{\mathbf V}_{ss}\bar{\mathbf x}_s,
\]
where $\widehat{\mathbf V}_{ss}$ is the block of the selected covariance estimator for $\boldsymbol\beta_s$. The quantity $v_q$ is the variance, across 1,000 simulated paths, of the $\tau$-quantile of a stationary AR process generated from the estimated autoregressive coefficients. With PCSE or DK standard errors, its innovations are resampled jointly by calendar time from the fitted innovations, which preserves their empirical contemporaneous dependence; with conventional standard errors, they are resampled independently. The corresponding covariances between the baseline level and the coefficients are computed from $-\bar{\mathbf x}_s'\widehat{\mathbf V}_{s\cdot}$.

The implemented expression requires two separate justifications, neither of which follows from Theorems~\ref{thm:co}--\ref{thm:vce} or Remark~\ref{rem:block}. First, $v_q$ must estimate $\operatorname{Var}(A_T)$. That requires an argument for the resampling scheme covering the fitted innovations, the estimated autoregressive dynamics, initialization, and the exact quantile statistic being simulated. Resampling innovations independently over time, even jointly across panels, also imposes stronger conditions than the mixing framework of A2. Moreover, a variance computed from a fixed number of simulated paths retains Monte Carlo error; a consistency statement would let that number increase. Second, the cross-covariance $\mathbf C_T$ must be negligible. Remark~\ref{rem:block} concerns orthogonality between the structural regression and autoregressive estimates, not between the empirical baseline quantile and the fitted slopes, and $\mathbf C_T$ is generally nonzero. Its omission is not necessarily conservative: the cross term can increase or decrease the variance. When the panel baseline densities differ, the implemented formula also uses $\bar{\mathbf x}_s$ in place of $\bar{\mathbf x}_f$.

The reported baseline quantile is a postestimation quantity distinct from the structural intercept covered by Theorems~\ref{thm:co}--\ref{thm:vce}. Its implemented variance combines a simulation-based estimate of baseline-quantile variability with a contribution from slope-estimation uncertainty. This calculation omits their cross-covariance and is therefore treated as an approximation rather than a covariance estimator established by Theorem~\ref{thm:vce}. Its finite-sample performance is assessed through the baseline-coverage results reported in the simulation study.

\end{document}